%% file: main.tex
\pdfoutput=1
\documentclass{article}

\usepackage{iclr2027_conference,times}

\input{math_commands.tex}

\usepackage{amsmath}
\usepackage{amssymb}
\usepackage{booktabs}
\usepackage{CJKutf8,longtable}
\usepackage{array}
\usepackage{float}
\usepackage{graphicx}
\usepackage{caption}
\usepackage{wrapfig}
\usepackage{microtype}
\usepackage{multirow}
\usepackage[table]{xcolor}
\usepackage{url}
\usepackage{xspace}
\usepackage{listings}
\usepackage[skins,breakable,listings]{tcolorbox}
\usepackage{hyperref}

\newtcblisting{paperprompt}[1]{
  enhanced,breakable,listing only,
  colback=black!3,colframe=black!55,colbacktitle=black!55,
  coltitle=white,fonttitle=\small\bfseries,title={#1},
  boxrule=0.4pt,arc=1mm,left=6pt,right=6pt,top=5pt,bottom=5pt,
  before skip=8pt,after skip=8pt,
  listing options={basicstyle=\footnotesize\ttfamily,
    breaklines=true,breakatwhitespace=false,columns=fullflexible,
    keepspaces=true,showstringspaces=false,
    literate={⊂}{{$\subset$}}1}
}

\hypersetup{
  hidelinks,
  pdftitle={FINALE: Reconstructing Local Supervision with Terminal-Anchored Replay for End-to-End Web Agents},
  pdfauthor={Lishui Fan, Zhiyuan Zhai, Jingyao Li, Bingjin Chen, Zheng-Fan Wu, Zhongxin Liu}
}

\newcommand{\method}{\textsc{Finale}\xspace}

\title{\textsc{Finale}: Reconstructing Local Supervision with Terminal-Anchored Replay for End-to-End Web Agents}

\author{\hspace{-6pt}\small Lishui Fan$^{1,2,4}$, Zhiyuan Zhai$^{3,4}$, Jingyao Li$^{4}$, Bingjin Chen$^{4}$, Zheng-Fan Wu$^{4\dagger}$, Zhongxin Liu$^{1,2\dagger}$ \\[4pt]
\hspace{-6pt}\normalfont\small $^{1}$College of Computer Science and Technology, Zhejiang University, China \\[1pt]
\hspace{-6pt}\normalfont\small $^{2}$The State Key Laboratory of Blockchain and Data Security, Zhejiang University, China \\[1pt]
\hspace{-6pt}\normalfont\small $^{3}$Fudan University, China \quad $^{4}$Baidu Inc., China
}

\iclrfinalcopy
\begin{document}

\maketitle
\begingroup
\renewcommand\thefootnote{\fnsymbol{footnote}}
\footnotetext[2]{Corresponding authors.}
\endgroup

\begin{abstract}
\input{sections/00_abstract}
\end{abstract}

\input{sections/01_introduction}
\input{sections/02_related_work}
\input{sections/03_problem_setup}
\input{sections/04_approach}
\input{sections/05_experimental_setup}
\input{sections/06_results_and_analysis}
\input{sections/07_conclusion}

\section*{Acknowledgments}
This research/project is supported by the National Natural Science Foundation of China (No.92582107) and Zhejiang Provincial Natural Science Foundation of China (No.LZ25F020003).

\input{sections/08_reproducibility_statement}
\input{sections/09_ethics_statement}
\input{sections/10_ai_use_statement}

\bibliography{references}
\bibliographystyle{iclr2027_conference}

\appendix
\input{sections/07_limitations}
\input{appendix/appendix}
\input{appendix/prompts}

\end{document}

%% file: math_commands.tex
\usepackage{amsmath,amsfonts,bm}

\def\eqref#1{equation~\ref{#1}}

\def\1{\bm{1}}

\DeclareMathAlphabet{\mathsfit}{\encodingdefault}{\sfdefault}{m}{sl}
\SetMathAlphabet{\mathsfit}{bold}{\encodingdefault}{\sfdefault}{bx}{n}



%% file: sections/00_abstract.tex
End-to-end Web development requires implementing and integrating interdependent features. Complete teacher trajectories demonstrate both local implementation and the overall development process. We investigate whether more explicit local supervision from existing teacher demonstrations can improve end-to-end performance beyond complete-trajectory training alone.
Identifying these local tasks is difficult because repeated file revisions leave multiple candidate endpoints, while local objectives and action boundaries remain unlabeled. We introduce \method, which reconstructs these tasks using retained file states and successful builds as observable endpoint anchors. It comprises two reconstruction workflows: ArtifactReplay groups file histories contributing to shared functionality retained in the delivered project, while BuildReplay extracts edit phases ending in successful builds. For each unit, \method recovers the repository prestate, synthesizes a local query from recorded target evidence, and uses endpoint-supported teacher actions as supervision for the model. We mix these units with complete trajectories for training. Across the Web and Game subsets of ArtifactsBench and Cookie-Bench, \method improves Qwen3.5-35B-A3B-Base to an average score of 47.29, surpassing its official post-trained counterpart by 17.2\%. Applied to Qwen3.6-27B, it raises the score from 40.73 to 62.22, comparable to DeepSeek-V4-Pro. Trained on the same teacher trajectories, \method exceeds complete-trajectory training by 3.79 and 3.29 points on the two backbones, while surpassing intermediate replay and same-target reweighting.

%% file: sections/01_introduction.tex
\section{Introduction}
\label{sec:introduction}

Developing an interactive Web application from a single user request requires an agent to implement and integrate interdependent features \citep{wang2024codeact,zhang2024agentohana,jiang2026agentic}. Complete teacher trajectories demonstrate this process at two levels: the overall development workflow and the local implementation work that realizes individual features. Training on these trajectories provides supervision for both, while the immediate objectives of local implementation often remain implicit in the application-level request and interaction history. We investigate whether more explicit supervision of local implementation capabilities can improve end-to-end development beyond complete-trajectory training alone.

\begin{figure}[t]
    \centering
    \captionsetup{skip=5pt}
    \includegraphics[width=0.86\linewidth]{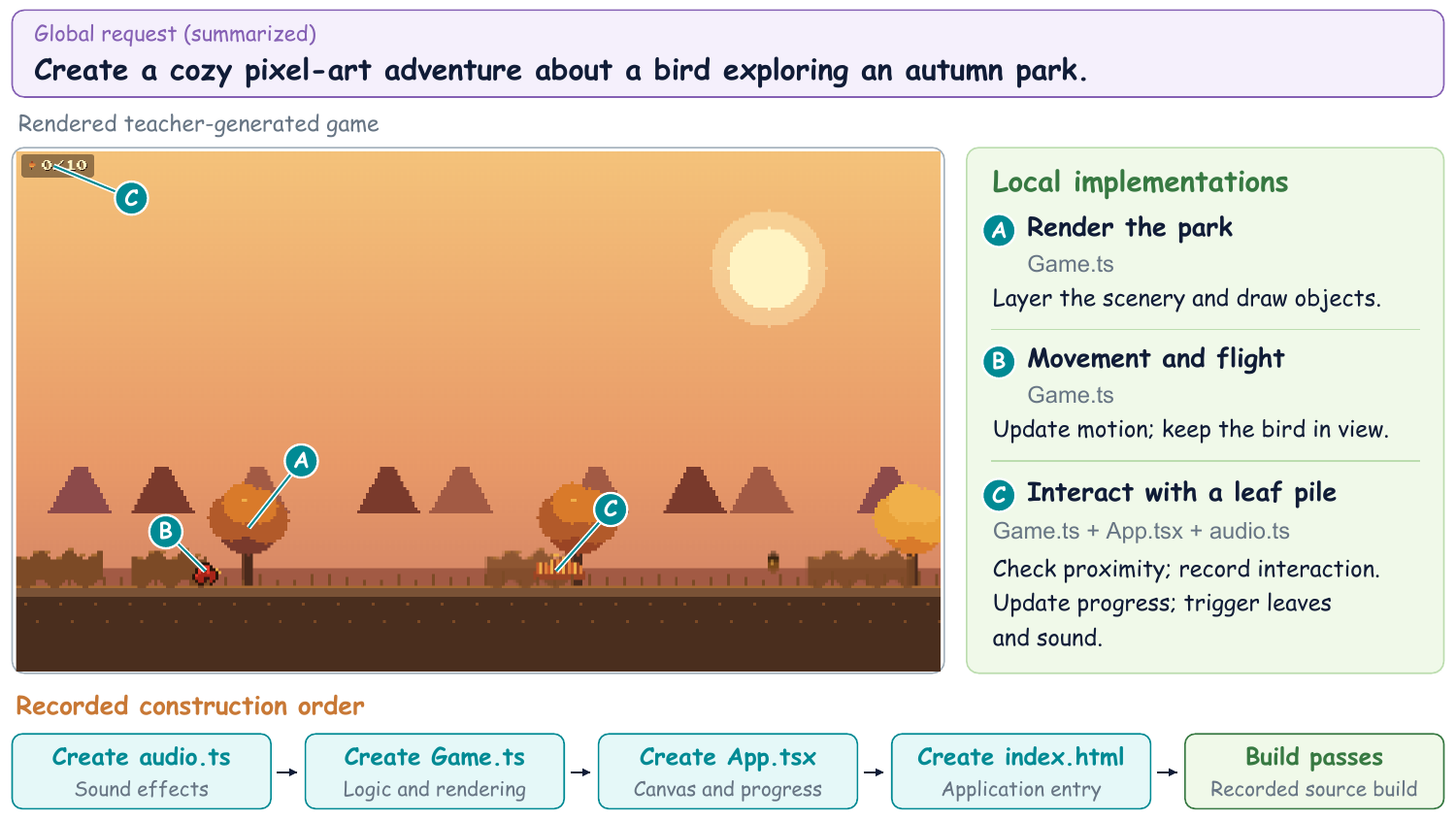}
    \caption{\textbf{One global request, several local implementations.}
    A rendered teacher-generated game. Callouts A--C link the scene, bird, and leaf pile to their implementation files.}
    \label{fig:motivation-example}
    \vspace{-6pt}
\end{figure}

Consider the game about a little bird exploring an autumn park in Figure~\ref{fig:motivation-example}. Building it involves rendering the environment, implementing movement and flight, making the camera follow the bird, and adding environmental interactions. Implementing an interaction with a leaf pile, for example, requires checking proximity, recording the interaction, updating exploration progress, and triggering visual and audio feedback. The development work needed to realize this objective connects game logic, interface updates, and feedback mechanisms, illustrating the coordinated implementation work that local supervision could target.

However, extracting such local tasks from complete trajectories is not straightforward. In our analysis of 2,000 Web-development trajectories, 55.30\% modify at least one previously written file again, leaving multiple versions of the same file along the development process. These versions offer several possible stopping points, but the trajectories provide no explicit labels for local objectives or action boundaries to guide the choice. Without an observable anchor, post hoc segmentation therefore makes it difficult to justify where a local training task should end.

Our central observation is that task-completing agent trajectories expose two observable result endpoints that can anchor the selection of target action sequences. A \emph{file terminal} occurs when a file reaches the state retained in the delivered project and is not changed again. A \emph{build terminal} is the repository snapshot after a phase of file-changing actions reaches a successful build. We call these \emph{result terminals}, providing reproducible evidence that the trajectory reaches a retained artifact state or a buildable project state.

Turning these endpoints into self-contained training examples poses two challenges. First, an endpoint supplies only a right-boundary anchor; recovering the corresponding start still requires a workflow-specific rule. Starting too late omits required edits; starting too early mixes unrelated changes. Second, an action interval alone is not a self-contained training example: it lacks both the project state before the first action and a local user query specifying what the interval should accomplish. Without these conditions, the model may misjudge whether the edits fit the current project, producing hallucinated changes that conflict with the actual repository state \citep{zhang2025codinghallucination}.

We introduce \method, which uses two reconstruction workflows to build terminal-anchored local supervision. \emph{ArtifactReplay} reconstructs implementation units anchored by file content retained at delivery, and \emph{BuildReplay} reconstructs repository-level edit phases anchored by successful builds. To address the first challenge, \emph{ArtifactReplay} traces each retained file back to its first effective modification and groups file histories that contribute to a shared functionality. \emph{BuildReplay} uses the first failed build or the previous successful build as the phase's left boundary.
To address the second challenge, \method recovers the actual project state before each interval by undoing recorded file-changing actions in reverse order, then provides the recovered state as repository context for the local task. An auxiliary model then synthesizes a local query using the global request, recovered prestate, and target evidence.
Finally, each local unit pairs the synthesized query with the recovered prestate and selected teacher action sequence, supervising endpoint-supported actions while retaining the remaining history as context. During training, local units are mixed with complete trajectories to retain supervision for the overall development process.

We evaluate \method across the Game and Web subsets of ArtifactsBench and Cookie-Bench using two starting backbones. Starting from Qwen3.5-35B-A3B-Base, \method attains an average Total score of 47.29, surpassing its official post-trained counterpart by 17.2\%. When applied to Qwen3.6-27B, \method raises the average Total score to 62.22, comparable to DeepSeek-V4-Pro. On both backbones, \method exceeds complete-trajectory training on the same teacher trajectories (47.29 vs.\ 43.50 and 62.22 vs.\ 58.93).
Further controlled experiments compare the replay workflows, terminal selection, and local conditioning. At matched processed-token budgets, \method outperforms complete-trajectory training, and the lead holds across three training seeds and under validation-based checkpoint selection. It also outperforms matched intermediate replay, same-target reweighting, and LLM-inferred hindsight boundaries, and removing either the local request or the prestate lowers performance, supporting the use of terminal anchors and local task conditioning. We release our code, trained models, and accompanying local-supervision dataset\footnote{\url{https://github.com/ZJUFLS/FINALE}} to support reproducibility and further research on Web-development agents.

%% file: sections/02_related_work.tex
\section{Related Work}
\label{sec:related-work}

\paragraph{Supervision from agent trajectories.}
CodeAct represents agent actions as executable code within multi-turn interactions, while AgentOhana unifies diverse trajectories into a standardized training format \citep{wang2024codeact,zhang2024agentohana}. Although training on these complete trajectories demonstrates end-to-end task execution, immediate implementation objectives remain implicit across long-context histories. Rather than training strictly end-to-end, \method extracts local implementation tasks from recorded trajectories and mixes them with complete trajectories to balance high-level process coordination with fine-grained implementation supervision.

\paragraph{Trajectory relabeling and selective supervision.}
Selective supervision and relabeling have been explored in prior code-generation and trajectory-based learning \citep{fan2025fgit,fan2026recode}. Hindsight Experience Replay~\citep{andrychowicz2017her} re-indexes transitions using achieved outcomes, while recent agent frameworks extract successful sub-trajectories \citep{li2022interactive}, annotate subgoals \citep{hashemzadeh2025subgoal}, or select critical steps with an LLM and mask loss on other steps \citep{chen2025atlas}. Similarly, HSL~\citep{li2026hsl} prompts an LLM to identify achieved goals and mask irrelevant steps in existing trajectories. \method differs fundamentally in how task boundaries and contexts are grounded: rather than relying on heuristic or LLM-inferred action boundaries, we ground endpoints in file state retained at delivery and recorded successful build outcomes. Moreover, \method rolls back the exact repository prestate to supply context, decoupling semantic query generation from deterministic state-transition verification. Section~\ref{sec:discussion} compares the two boundary choices on the same source trajectories.

%% file: sections/03_problem_setup.tex
\section{Problem Formulation}
\label{sec:problem}

We formulate the task of mapping a successful application-level agent trajectory into terminal-anchored local units that provide targeted supervision alongside complete trajectories. At the event level, an input trajectory is represented as
\begin{equation}
    \tau=(q^G,S_T,(e_t)_{t=1}^{T}),
    \label{eq:source-trajectory}
\end{equation}
where $q^G$ denotes the global task instruction, $S_T$ is the delivered repository state after the final event $e_T$, and each event $e_t = (c_t, o_t)$ pairs a tool call $c_t$ with its corresponding execution observation $o_t$ in chronological order.

From $\tau$, \method constructs a terminal-anchored local unit of the form
\begin{equation}
    u=(q_u,P_u,Y_u,m_u),
    \label{eq:replay-unit}
\end{equation}
where $Y_u = (e_b, \ldots, e_e)$ is a contiguous span of source events indexed by $1 \le b \le e \le T$, ending at an observable result recorded in the trajectory. $q_u$ is a natural language query describing the immediate objective of $Y_u$, $P_u$ serializes the repository prestate $S_{b-1}$ preceding event $e_b$ as file paths and contents, and $m_u$ selects the tool calls in $Y_u$ that receive supervision. Teacher actions in $Y_u$ are reused from the source trajectory.

\paragraph{Training objective.}
Training mixes local replay units with complete trajectories.
Let $C$ denote the serialized conditioning prefix and $X$ the tokenized interaction sequence. For a local unit, $C$ serializes $(q_u,P_u)$ and $X$ serializes $Y_u$; tokens in tool calls selected by $m_u$ receive supervision, while all other tokens have zero loss. For a complete trajectory, $C$ serializes $q^G$ and $X$ serializes the full interaction history with its original source loss mask. Writing the token-level mask as $\bar m_r\in\{0,1\}$, both types use the same objective:
\begin{equation}
    \ell(\theta; C,X)
    =-\sum_{r=1}^{|X|}\bar m_r
    \log p_\theta(X_r\mid C,X_{<r}).
    \label{eq:local-unit-loss}
\end{equation}

%% file: sections/04_approach.tex
\section{\method}
\label{sec:method}
\method constructs terminal-anchored local training units from complete, successful trajectories. ArtifactReplay uses delivered file contents as endpoints, while BuildReplay uses repository states after successful builds. Within each extracted span, both workflows retain the recorded events and assign supervision to terminal-supported writes and their supporting actions.

\begin{figure*}[t]
    \centering
    \captionsetup{skip=5pt}
    \includegraphics[width=0.92\textwidth]{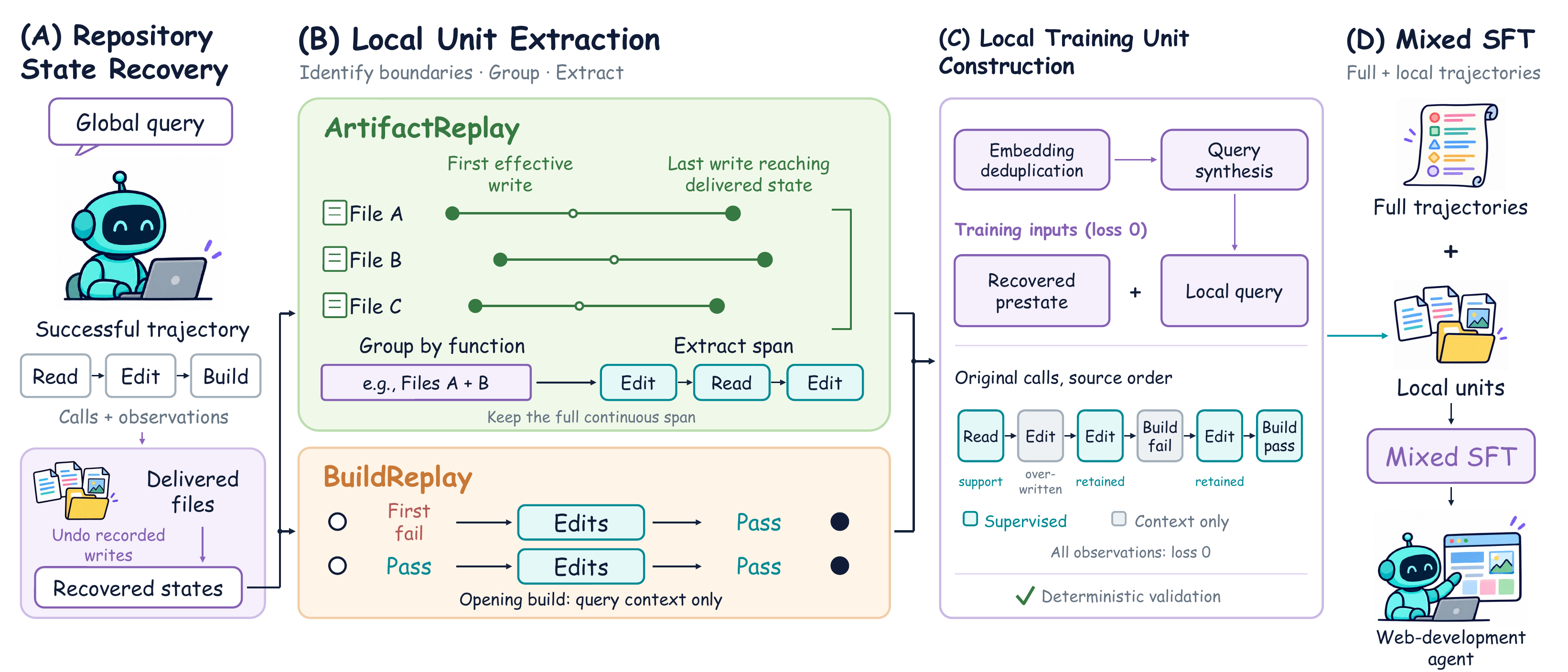}
    \caption{Overview of \method.}
    \label{fig:overview}
    \vspace{-8pt}
\end{figure*}

Figure~\ref{fig:overview} outlines the four stages of \method. \textit{(A)~Repository State Recovery} reconstructs repository states from recorded observations and file modifications; \textit{(B)~Local Unit Extraction} selects endpoints and start boundaries, then forms continuous source spans with call-level supervision masks; \textit{(C)~Local Training Unit Construction} renders the prestate, filters near-duplicates, synthesizes a local query, and validates the unit against deterministic gates; and \textit{(D)~Mixed SFT} interleaves the accepted local units with complete trajectories for supervised fine-tuning.

\subsection{Repository State Recovery}
\label{sec:state-recovery}

For an extracted replay sequence $Y_u=(e_b,\ldots,e_e)$, we reconstruct its start state $S_{b-1}$ by inverting recorded writes backward from the known terminal files. A unit is retained when every write can be inverted unambiguously and forward replay reproduces the terminal state.
To recover this start state, the state-recovery module combines authoritative state observations, such as \texttt{list\_files} and full-file \texttt{read\_file} results, with deterministic state-changing calls, such as \texttt{create\_file} and \texttt{edit\_file}, to reconstruct the state trace.

\subsection{Local Unit Extraction}

\paragraph{ArtifactReplay.}
\label{sec:artifact-replay}
To identify the start boundary and endpoint for each candidate delivered file $f$, let $F_f = S_T[f]$ denote its content at delivery, and let $S_t$ denote the recovered repository state after event $e_t$. ArtifactReplay defines:
\begin{equation}
\begin{aligned}
\mathcal{W}_f &= \{t : c_t \text{ writes } f,\ S_t[f] \ne S_{t-1}[f]\},\\
b_f &= \min \mathcal{W}_f, \qquad
d_f = \max \{t \in \mathcal{W}_f : S_t[f] = F_f\}, \qquad
I_f = \{b_f, \ldots, d_f\}.
\end{aligned}
\label{eq:artifact-file-interval}
\end{equation}
Here, $\mathcal{W}_f$ collects the event indices of effective writes to $f$, $b_f$ marks the first effective write, and $d_f$ marks the final write that reaches terminal content $F_f$. $I_f$ spans the trajectory from the initial state-changing modification to the final terminal-converging write.

Although the interval $I_f$ bounds the file's edit history, individual writes within it may still include temporary edits or formatting changes later superseded. To select write calls containing changes retained at delivery, we use a deterministic alignment check, \textsc{TerminalMatch}. For each write event $t \in I_f$, \textsc{TerminalMatch} compares the pre- and post-write states ($S_{t-1}[f]$ and $S_t[f]$) against the delivered content $F_f$, setting $z_t^f = 1$ when an added token persists at a uniquely aligned position in $F_f$ or a deleted token remains absent. The tool-call supervision mask is
\begin{equation}
\begin{aligned}
z_t^f
  &= \mathbf{1}\!\left[t\in\mathcal{W}_f \land
     \operatorname{TerminalMatch}(S_{t-1}[f],S_t[f],F_f)\right],\\
m_t^f
  &= \mathbf{1}\!\left[z_t^f=1 \lor \mathrm{Support}_t^f
     \lor \mathrm{PassBuild}_t\right].
\end{aligned}
\label{eq:artifact-terminal-mask}
\end{equation}
$\mathrm{Support}_t^f$ selects prior Read or Locate calls that directly inform a positive write by retrieving its target path or required code context. $\mathrm{PassBuild}_t$ denotes a passing build within $I_f$. All observations $o_t$, failed builds, non-supporting Read or Locate calls, and write calls without qualifying terminal-retained changes carry zero loss.

Single-file intervals can be semantically incomplete when a feature spans interdependent files. Given the delivered application, we first identify the set of eligible candidate files $\mathcal{E}_A = \{f : \exists t \in I_f,\ z_t^f = 1\}$ that contain terminal-supported edits. Based on each file's terminal content and modification history, an auxiliary model, \emph{GroupLM}, proposes functional groups of candidate files that jointly implement a shared objective. We then normalize these proposals by removing duplicate groups and strict supersets of narrower groups, rejecting any grouping that leaves an eligible file uncovered. The accepted group family $\mathcal{G} = \{G_k\}$ satisfies
\begin{equation}
\forall k,\ G_k\subseteq\mathcal{E}_A,\qquad
\bigcup\nolimits_k G_k=\mathcal{E}_A,\qquad
\forall j\ne k,\quad
G_j\not\subsetneq G_k \ \land\ G_k\not\subsetneq G_j.
\label{eq:artifact-groups}
\end{equation}
These conditions enforce that every group contains only eligible files, all eligible files are covered, and no surviving group is a strict subset of another. Partial overlaps remain valid; for example, a shared type-definition file may support both a backend handler group and a frontend component group.

To construct the replay sequence while preserving event order across multiple files, ArtifactReplay spans the full timeline from the earliest to the latest edit within group $G$, and extends the boundaries to ensure that all tool calls, observations, and messages remain fully paired:
\begin{equation}
\begin{aligned}
U_G &= \bigcup\nolimits_{f\in G} I_f,\qquad
K_G^{(0)}=[\min U_G,\max U_G],\\
K_G^\star &= \mathrm{Close}(K_G^{(0)}),\qquad
Y_G=(e_t)_{t\in K_G^\star},\\
m_t^G &=
\begin{cases}
\max_{f\in G:\,t\in I_f}m_t^f, & t\in U_G,\\
0, & t\in K_G^\star\setminus U_G.
\end{cases}
\end{aligned}
\label{eq:artifact-carrier}
\end{equation}
Here, $K_G^\star$ minimally extends the span to preserve complete tool-call observation pairs and messages. Within $U_G$, the resulting sequence $Y_G$ inherits the file-level supervision masks, including those for terminal-supported writes, selected Read or Locate calls, and passing builds. Events added only by the continuous hull or closure, as well as writes to files outside $G$, receive zero loss.

\paragraph{BuildReplay.}
\label{sec:build-replay}
BuildReplay designates the repository state $S_{\beta_b}$ of a passing build $e_{\beta_b}$ as the local terminal state, with a preceding qualifying build $e_{\beta_a}$ defining the left boundary. It extracts the intervening edit phase $(e_t)_{t \in (\beta_a, \beta_b]}$, where $\beta_i$ denotes the source-event index of the $i$th build.

Within a trajectory's build sequence, let $\beta_1 < \cdots < \beta_M$ denote the build-event indices with outcomes $r_i \in \{\mathrm{Fail}, \mathrm{Pass}\}$. BuildReplay extracts candidate intervals $I_B = (\beta_a, \beta_b]$ of two types:
(1)~\emph{fail-to-pass} (FP) spanning from the first failure in a failing run to the next passing build;
(2)~\emph{pass-to-pass} (PP) spanning consecutive passing builds with at least one intervening file write.

Both interval types are left-open and right-closed. The opening build reflects the unit's starting condition; it is omitted from the replay sequence $Y_u$ and serves solely as context for local query generation. The closing passing build and its observation are retained as the verified endpoint.

At endpoint $\beta_b$, each edited file has local terminal content $F_{f,b} = S_{\beta_b}[f]$. BuildReplay applies the same \textsc{TerminalMatch} alignment and support criteria against $F_{f,b}$, setting $m_t^B = 1$ only for endpoint-supported writes, their supporting Read or Locate calls, and the final passing build. All other events, including intermediate failed builds and unaligned writes, have $m_t^B = 0$.

\subsection{Local Training Unit Construction}
\label{sec:context-query-audit}

For each extracted event span $Y_u$, prestate rendering formats the reconstructed prestate $P_u$ as synthetic directory listings and full-file read calls prepended to $Y_u$, providing the repository context immediately preceding event $e_b$. These synthetic prestate interactions carry zero loss.

Across distinct source trajectories, repeated boilerplate edits can introduce redundant supervision (for example, identical TypeScript ambient declarations for static asset imports that differ only in quote style or file extension). Before query generation, we represent the loss-bearing code modifications of each candidate unit using Qwen3-Embedding-8B, and greedily remove near-duplicates whose cosine similarity exceeds a predefined threshold, which we set to 0.90.

Next, an auxiliary model, \emph{QueryLM}, synthesizes the local query $q_u$ as a concise, coherent local objective. For both ArtifactReplay and BuildReplay units, QueryLM is conditioned on the target file paths, the global user instruction $q^G$, the rendered prestate $P_u$, and the target messages, augmented with workflow-specific evidence---GroupLM's shared-function and file-role descriptions for ArtifactReplay, and the opening build evidence for BuildReplay (Appendix Table~\ref{tab:query-inputs}).

Finally, deterministic validation checks audit each candidate unit before inclusion.
We retain a unit only when its prestate is recovered unambiguously, replaying the recorded file mutations from that state reproduces the selected endpoint, source messages and tool-call--observation pairs remain complete, at least one endpoint-supported write receives supervision, and the synthesized query passes post-generation target-leakage gates (Appendix~\ref{app:query-serialization}).
Accepted units instantiate the unified interface $u = (q_u, P_u, Y_u, m_u)$ defined in Section~\ref{sec:problem}.

%% file: sections/05_experimental_setup.tex
\section{Experimental Setup}
\label{sec:experimental-setup}

\paragraph{Benchmarks and Metrics.}
We evaluate Web generation on ArtifactsBench and Cookie-Bench.

From ArtifactsBench~\citep{zhang2025artifactsbench}, we select the Game Development (413 tasks) and Web Applications (438 tasks) subsets. A multimodal judge evaluates the request, generated code, and browser screenshots across ten visual and code-related dimensions. We report Total averaged over all tasks in each scenario (evaluator details in Appendix~\ref{app:benchmark-evaluator-details}).

From Cookie-Bench~\citep{yang2026cookiebench}, we select 156 Mini-game pages as Game and 114 Interactive application pages as Web using the released category labels. We use Cookie-Bench's static evaluator and report Functionality, Aesthetics, and Total, which combines the two dimensions, on a 0--100 scale. Benchmark details and score computation are provided in Appendix~\ref{app:benchmark-evaluator-details}.

\paragraph{Evaluation.}
We evaluate overall performance on all tasks in the selected Game and Web subsets of both benchmarks using Claude-Sonnet-4.6 as the judge for the main results (Table~\ref{tab:main-results}), motivated by its strong performance in visual aesthetic judgment and interaction-grounded UX assessment~\citep{vab2026,wang2026uxbench}. For component ablations and controlled comparisons, we use a shared, frozen subset of 200 queries (50 per benchmark scenario; additional task resamplings judged by Qwen2.5-VL-72B-Instruct are reported in Appendix~\ref{app:subset-stability}) evaluated with the same Claude-Sonnet-4.6 judge. We also re-judge both tracks with Qwen2.5-VL-72B-Instruct, an open-weight model commonly used as a visual critic in Web generation~\citep{zhang2025artifactsbench,li2025relook} (Appendix~\ref{app:judge-robustness}). All evaluations score single-attempt generation ($K=1$). All models run in the same harness with identical prompts, tools, and a 60-step limit (Appendix~\ref{app:harness}).

\paragraph{Baselines.} We train \method from two starting checkpoints: Qwen3.5-35B-A3B-Base~\citep{qwen2026qwen35base} and Qwen3.6-27B~\citep{qwen2026qwen36model}. Same-backbone baselines include both original checkpoints and the official post-trained Qwen3.5-35B-A3B~\citep{qwen2026qwen35instruct}. We further compare against state-of-the-art open-weight models across two groups: comparable-scale general code and Web-specialized models, including Qwen3-Coder-30B-A3B-Instruct~\citep{qwen2025qwen3codermodel}, FrontCoder-30B-A3B~\citep{feng2026frontcoder}, and FullStack-Learn-LM-30B-A3B~\citep{lu2026fullstackagent}; and models with over 100B total parameters, including Qwen3.5-122B-A10B~\citep{qwen2026qwen35model}, DeepSeek-V4-Flash, and DeepSeek-V4-Pro~\citep{deepseek2026v4model}.

\paragraph{Training data.}
Our source trajectories for Web applications and games are generated by Claude Opus 4.7~\citep{anthropic2026opus47} using an in-house agent scaffold. Given a user request, the teacher agent starts from a clean React template and implements the application through file-reading, file-editing, and build commands. No benchmark prompt is copied into training; Appendix~\ref{app:overlap} gives the request sources, the trajectory-success criterion, and the overlap checks. Appendix~\ref{app:trajectory-collection} summarizes the construction inputs and points to the auxiliary prompts. We employ DeepSeek-V4-Flash for GroupLM and QueryLM.
Our final dataset comprises 39,430 successful complete trajectories, 82,713 ArtifactReplay units, and 5,416 BuildReplay units.

\paragraph{Training configuration.}
We train both \method variants on the same mixed dataset of complete trajectories and local replay units for two epochs (682 optimization steps), using identical hyperparameters. Training uses SWIFT with BF16 precision, sequence packing, a maximum context length of 131,072 tokens, and a global batch size of 48 (more details in Appendix~\ref{app:training-budgets}).

%% file: sections/06_results_and_analysis.tex
\section{Results and Analysis}
\label{sec:results}

\subsection{Overall Performance}
\label{sec:overall-performance}

Table~\ref{tab:main-results} compares \method with same-backbone, general-purpose and code, Web-specialized, and larger open-weight models on the selected Game and Web subsets of ArtifactsBench and Cookie-Bench.
\method improves end-to-end performance on both backbones, with higher Total scores in all four benchmark scenarios. Across the four benchmark scenarios, the \method variant trained from Qwen3.5-35B-A3B-Base achieves an average Total score of 47.29, surpassing the official post-trained Qwen3.5-35B-A3B (40.36) by 6.93 points (17.2\%). Applying the same training recipe to Qwen3.6-27B raises its average score from 40.73 to 62.22 (+21.49 points; 52.8\%). This 27B variant is comparable to DeepSeek-V4-Pro (62.22 vs.\ 59.05) and outperforms the 4.5$\times$ larger Qwen3.5-122B-A10B under both judges. Relative to trajectory-level supervision, Full-only trained on the same complete trajectories trails \method by 3.79 points on 35B and 3.29 points on 27B, with these orderings preserved under the Qwen2.5-VL-72B judge (Appendix~\ref{app:judge-robustness}).

\input{tables/main_results}

\subsection{Component Ablation}
\label{sec:component-ablation}
To examine the effectiveness of our data recipe, all component ablations start from Qwen3.5-35B-A3B-Base across six configurations evaluated on the shared 200-query benchmark subset (Table~\ref{tab:controlled-results}):
(1)~\textbf{Full-only} trains exclusively on complete successful trajectories for two epochs (283 steps);
(2)~\textbf{Full-only$^{\dagger}$} trains on the same complete trajectories while matching \method's 682 optimization steps;
(3)~\textbf{Full+A} augments complete trajectories with ArtifactReplay units (640 steps);
(4)~\textbf{Full+B} augments them with BuildReplay units (325 steps);
(5)~\textbf{\method{}$^{\dagger}$} trains the combined mixed recipe at Full-only's 283-step budget (one pass over complete trajectories plus local units); and
(6)~\textbf{\method\ (Full+A+B)} combines both local sources at the full two-epoch 682-step budget.
Under the Qwen2.5-VL-72B judge, \method also scores highest on two additional 200-task resamplings (Appendix~\ref{app:subset-stability}).

\paragraph{Local supervision improves on complete-trajectory training.}
\method outperforms the two-epoch Full-only baseline (48.6 vs.\ 45.0 Avg.) and the 682-step Full-only$^{\dagger}$ control (38.0). In the latter comparison, processed-token budgets are close (4.247B vs.\ 4.222B), while positive-supervision tokens differ (1.934B vs.\ 3.023B). At Full-only's own 283-step budget (1.757B vs.\ 1.752B tokens), \method{}$^{\dagger}$ still leads (46.6 vs.\ 45.0; 44.70 vs.\ 43.50 on the full sets); with validation-selected checkpoints, \method leads Full-only 50.5 vs.\ 45.5 (Appendix~\ref{app:matched-budget}). At 283 steps, \method{}$^{\dagger}$ sees complete trajectories only once, which keeps its margin small. At 682 steps \method keeps two full passes and spends the extra tokens on local units, whereas Full-only$^{\dagger}$ can only repeat the same trajectories. These results favor the mixed-training recipe under both comparisons; Appendix~\ref{app:training-budgets} details the aggregate training budgets. One possible explanation is that local supervision makes the connection between a requested change and its implementing actions explicit, helping the model learn when and how to apply useful edits that transfer to end-to-end generation.

\begin{table}[!t]
\centering
\input{tables/controlled_results}
\par\medskip
\begin{minipage}[t]{0.43\linewidth}
  \centering
  \begin{minipage}[c][120pt][c]{\linewidth}
    \centering
    \includegraphics[width=\linewidth,trim=22bp 25bp 40bp 2bp,clip]{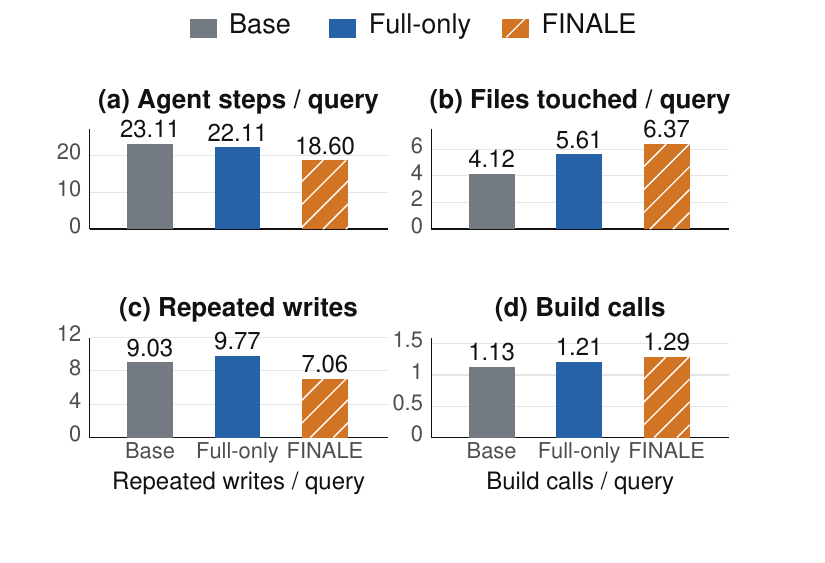}
  \end{minipage}
  \captionsetup{font=footnotesize,justification=raggedright,singlelinecheck=false}
  \captionof{figure}{Interaction and tool-use behavior across Base, Full-only, and \method.}\label{fig:atomic-behavior-comparison}
\end{minipage}%
\hfill
\begin{minipage}[t]{0.29\linewidth}
  \centering
  \begin{minipage}[c][120pt][c]{\linewidth}
    \centering
    \includegraphics[width=\linewidth]{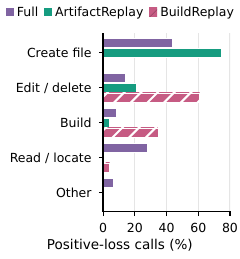}
  \end{minipage}
  \captionsetup{font=footnotesize,justification=raggedright,singlelinecheck=false}
  \captionof{figure}{Distribution of positive-loss tool calls.}\label{fig:supervised-action-composition}
\end{minipage}%
\hfill
\begin{minipage}[t]{0.24\linewidth}
  \centering
  \begin{minipage}[c][120pt][c]{\linewidth}
    \centering
    \includegraphics[width=\linewidth]{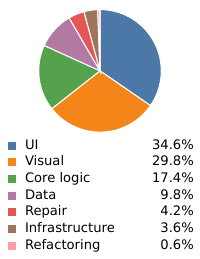}
  \end{minipage}
  \captionsetup{font=footnotesize,justification=raggedright,singlelinecheck=false}
  \captionof{figure}{Semantic analysis of targets.}\label{fig:terminal-target-semantic-composition}
\end{minipage}
\vspace{-1.0em}
\end{table}

\paragraph{\method exhibits broader file coverage with fewer steps and repeated writes.} We further compare the inference behavior of Base, Full-only, and \method on the same 200 evaluation queries (Figure~\ref{fig:atomic-behavior-comparison}). \method averages 18.60 agent steps (decision rounds) per query, reducing step count by 15.9\% relative to Full-only (22.11) and 19.5\% relative to Base (23.11; panel~(a)). Meanwhile, the number of distinct files touched per query increases from 5.61 (Full-only) to 6.37 (panel~(b)), counting unique paths across create, edit, and delete actions. Despite this broader scope, repeated writes beyond the first write to a file drop from 9.77 to 7.06 per query (panel~(c)), while build frequency remains essentially unchanged (1.21 vs.~1.29 calls per query; panel~(d)).

\paragraph{The combined recipe performs best among the component variants.}
Combining ArtifactReplay and BuildReplay yields the highest Avg. score of 48.6, compared with 45.3 for Full+A and 47.0 for Full+B. Under the Qwen2.5-VL-72B judge, Full+A scores below Full-only, and blinded human annotators prefer Claude-Sonnet-4.6 in 16 of 21 audited disagreements (Appendix~\ref{app:judge-robustness}). Over three training seeds, mean Avg. scores are 44.8 for Full-only, 46.3 for Full+A, 46.3 for Full+B, and 48.3 for \method, with \method best in every seed (Appendix~\ref{app:seed-variance}). Full+A (640 steps) and \method (682 steps) have similar schedules, and longer training alone lowers Full-only, so the 2.0-point mean gain from Full+A to \method comes from adding BuildReplay rather than from extra steps. \method also ends with a passing build on 89.0\% of tasks (81.5--84.5\% for the other component arms) and reaches the step limit on 3.5\% (7.5--10.0\%). Their supervision nevertheless has different emphases: ArtifactReplay guides the cold-start creation of standalone components and assets, whereas BuildReplay trains the model to iteratively modify existing code guided by build feedback. Figure~\ref{fig:supervised-action-composition} shows these different emphases: file creation accounts for 74.2\% of ArtifactReplay's positive-loss tool calls, whereas editing/deletion and building account for 60.8\% and 34.6\% of BuildReplay's calls, respectively.

\subsection{Discussion}
\label{sec:discussion}
We investigate two central questions in our supervision design: \emph{which} actions to supervise (target selection) and \emph{how} to present them (local conditioning), and conclude with a case study.

\paragraph{Terminal-anchored supervision outperforms matched intermediate trajectory replay.}
To assess whether supervision should prioritize terminal outcomes over intermediate trajectory states, we compare \method against Matched Intermediate Replay, which constructs local training units from nonterminal action windows in the source trajectories. Both configurations train on the same source-trajectory pool for 682 steps under matched target-length distributions (Appendix Table~\ref{tab:training-budgets}), while \method selectively supervises actions grounded in delivered files or passing-build endpoints.

As shown in Table~\ref{tab:controlled-results}, \method outperforms Matched Intermediate Replay (48.6 vs.~40.3 Avg.). One hypothesis is that nonterminal windows omit edits needed to complete a local modification, and such incomplete supervision may make it harder for the trained model to produce buildable projects. Consistent with this hypothesis, on the evaluation queries, \method achieves a higher recorded build-completion rate of 89.0\% (178/200) compared to 74.0\% (148/200) for Matched Intermediate Replay.

\paragraph{Local replay outperforms same-target reweighting.}
We further investigate whether observed gains can be obtained by upweighting selected actions within full trajectories. Same-Target Reweighting retains the original global prompt and execution history while assigning selected target tokens a loss weight of 2. It uses the same two-epoch schedule as Full-only, without adding local units.
As reported in Table~\ref{tab:controlled-results}, this baseline achieves 42.3 Avg., below Full-only (45.0) and \method (48.6). Thus, doubling the selected targets' weights does not reproduce the gain in this setting. This highlights the advantage of \method's local task formulation: pairing terminal actions with a local request and repository prestate provides state-specific supervision that simple token reweighting cannot replicate. Ablating either component confirms its necessity: with the training data and 682-step budget fixed, replacing the local request with the global request lowers Avg. from 48.6 to 43.4, while removing the prestate lowers it to 46.3. Pairing a global query with a local edit window creates a scope mismatch between the application-level prompt and module-level supervision, whereas omitting the prestate forces the model to generate edits without visibility into existing files, imports, and interfaces.

\paragraph{Terminal anchors outperform LLM-inferred boundaries.}
We run HSL~\citep{li2026hsl} on the same trajectories, with DeepSeek-V4-Flash inferring sub-goals and relevant actions and all later steps identical to \method. HSL reaches 46.1 Avg. vs.\ 48.6 for \method; on 6,127 sampled trajectories, 74\% of its spans only partially overlap a \method unit and 13\% overlap none. An LLM-inferred span can end at code that the teacher later rewrites, or at a goal judged complete before any passing build, whereas every \method unit ends at code retained at delivery or verified by a build.

\paragraph{Gains from \method transfer across agent harnesses.}
Because \method anchors supervision in repository file states and build outcomes rather than scaffold-specific prompts or tool schemas, its unit construction applies directly to any agent framework that edits files and runs builds. To test whether the resulting policy gains also transfer beyond our training scaffold, we evaluate the 27B models zero-shot in OpenCode, a widely used open-source agent, using its default prompt and tools on the 200-query subset. \method-27B still outperforms Full-only-27B (56.0 vs.\ 54.6) and its backbone (46.8). Both fine-tuned variants score 5--6 points lower than in our training environment due to single-scaffold training (Appendix~\ref{app:harness}).

\paragraph{Semantic diversity of \method supervision.}
To characterize the diversity of local supervision, we analyzed a uniform random sample of 500 source-distinct terminal targets classified by DeepSeek-V4-Flash using the taxonomy in Appendix~\ref{app:semantic-classification-prompt}. As shown in Figure~\ref{fig:terminal-target-semantic-composition}, the targets span diverse development tasks. UI and interaction (34.6\%, 173/500), visual assets (29.8\%, 149/500), and core logic (17.4\%, 87/500) form the primary categories, complemented by data and content (9.8\%, 49/500), repair and robustness (4.2\%, 21/500), infrastructure and integration (3.6\%, 18/500), and refactoring (0.6\%, 3/500). Rather than teaching a single editing pattern, \method exposes the model to diverse, bounded subproblems encountered across application development. Alongside this semantic breadth, a blinded audit of 100 units confirms the quality of the extracted supervision: 94\% and 92\% of synthesized requests are faithful to the underlying edits on ArtifactReplay and BuildReplay, respectively, only 4\% are over-specified, and none contain substantial supervised code that is later replaced (Appendix~\ref{app:unit-audit}).

\begin{figure}[!htbp]
\centering
\includegraphics[width=0.86\linewidth]{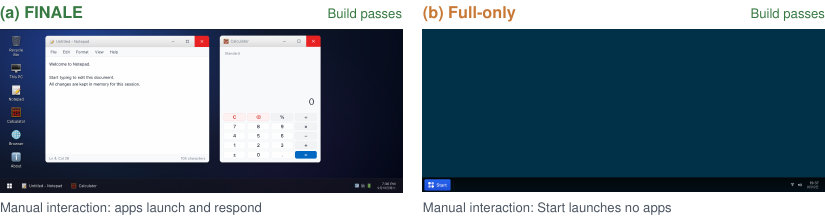}
\captionsetup{font=small,skip=4pt}
\caption{Windows-like applications generated for the same task.}
\label{fig:case-study-270}
\vspace{-8pt}
\end{figure}

\paragraph{Case study of functional completeness.}
Beyond quantitative benchmarks, qualitative inspection across generation outputs indicates that \method can produce more functionally complete and interactive applications. For example, in \texttt{artifactsbench\_270} (Figure~\ref{fig:case-study-270}), models trained with \method and with complete trajectories alone both produce buildable code for a Windows-style multi-window desktop. However, manual interaction reveals clear differences in execution completeness: \method provides working launch paths for bundled applications like Calculator and Notepad, enabling concurrent multi-window operations and interactive arithmetic. In contrast, while Full-only renders a visually plausible desktop and taskbar, its Start button cannot launch applications, leaving the core application suite inaccessible (event-handling diagnostic details in Appendix~\ref{app:case-diagnostics}). More examples are presented in Appendix~\ref{app:more-examples}. In a blinded human comparison on 100 randomly sampled tasks with live interaction, \method wins 36, ties 33, and loses 31 against Full-only (Appendix~\ref{app:judge-robustness}).

%% file: tables/main_results.tex
\begin{table}[tb]
  \centering
\captionsetup{skip=5pt}
  \small
  \setlength{\tabcolsep}{2pt}
  \renewcommand{\arraystretch}{1.04}
  \resizebox{\linewidth}{!}{%
  \begin{tabular}{lc*{9}{r}}
    \toprule
    \multirow{3}{*}{\textbf{Model}} & \multirow{3}{*}{\textbf{Size}}
      & \multicolumn{2}{c}{\textbf{ArtifactsBench}}
      & \multicolumn{6}{c}{\textbf{Cookie-Bench}}
      & \multirow{3}{*}{\textbf{Avg.}} \\
    \cmidrule(lr){3-4}\cmidrule(lr){5-10}
      & & \multicolumn{1}{c}{Game} & \multicolumn{1}{c}{Web}
      & \multicolumn{3}{c}{Game} & \multicolumn{3}{c}{Web} & \\
    \cmidrule(lr){5-7}\cmidrule(lr){8-10}
      & & Total & Total & Func. & Aes. & Total & Func. & Aes. & Total & \\
    \midrule
    DeepSeek-V4-Pro & 1.6T/49B
      & 70.69 & \textbf{54.36} & \textbf{79.50} & \textbf{62.00} & \textbf{59.33} & 71.50 & 59.00 & 51.83 & \textbf{59.05} \\
    DeepSeek-V4-Flash & 284B/13B
      & \textbf{71.91} & 49.04 & 46.00 & 37.00 & 26.50 & 73.00 & 62.00 & 54.33 & 50.45 \\
    Qwen3.5-122B-A10B & 122B/10B
      & 53.26 & 38.98 & 71.00 & 57.00 & 50.67 & \textbf{80.50} & \textbf{62.50} & \textbf{60.50} & 50.85 \\
    \addlinespace[3pt]
    Qwen3-Coder-30B-A3B & 30B/3B
      & 39.10 & 37.17 & 54.50 & 41.00 & 33.00 & 66.00 & 42.50 & 40.67 & 37.49 \\
    FrontCoder-30B-A3B & 30B/3B
      & 48.63 & 40.65 & 58.50 & 58.50 & 42.50 & 60.00 & 53.00 & 41.33 & 43.28 \\
    FullStack-Learn-LM-30B-A3B & 30B/3B
      & 28.55 & 25.38 & 36.55 & 28.08 & 23.31 & 42.01 & 29.25 & 28.07 & 26.33 \\
    \midrule
    Qwen3.5-35B-A3B-Base & 35B/3B
      & 39.22 & 27.32 & 42.50 & 40.00 & 25.67 & 54.00 & 44.50 & 34.00 & 31.55 \\
    Qwen3.5-35B-A3B & 35B/3B
      & 44.58 & 36.71 & 54.50 & 46.50 & 34.83 & 67.00 & 51.50 & 45.33 & 40.36 \\
    Full-only (Qwen3.5-35B-A3B) & 35B/3B
      & 49.74 & 41.51 & 57.72 & 56.35 & 40.93 & 59.91 & 54.70 & 41.82 & 43.50 \\
    \rowcolor{blue!7}
    \textbf{\method\ (Qwen3.5-35B-A3B)} & 35B/3B
      & \textbf{50.38} & \textbf{43.44} & \textbf{59.50} & \textbf{61.00} & \textbf{44.17} & \textbf{68.50} & \textbf{61.50} & \textbf{51.17} & \textbf{47.29} \\
    {$\Delta$ over Base} &
      & \textcolor{black!65}{+11.16} & \textcolor{black!65}{+16.12} & & & \textcolor{black!65}{+18.50} & & & \textcolor{black!65}{+17.17} & \textcolor{black!65}{+15.74} \\
    \midrule
    Qwen3.6-27B & 27B
      & 44.19 & 39.39 & 67.00 & 50.50 & 44.83 & 56.50 & 42.00 & 34.50 & 40.73 \\
    Full-only (Qwen3.6-27B) & 27B
      & 59.64 & 44.48 & 80.00 & 66.87 & 61.43 & 86.20 & 72.11 & 70.17 & 58.93 \\
    \rowcolor{blue!7}
    \textbf{\method\ (Qwen3.6-27B)} & 27B
      & \textbf{63.23} & \textbf{51.26} & \textbf{80.50} & \textbf{67.14} & \textbf{62.86} & \textbf{87.62} & \textbf{72.48} & \textbf{71.54} & \textbf{62.22} \\
    {$\Delta$ over Qwen3.6-27B} &
      & \textcolor{black!65}{+19.04} & \textcolor{black!65}{+11.87} & & & \textcolor{black!65}{+18.03} & & & \textcolor{black!65}{+37.04} & \textcolor{black!65}{+21.49} \\
    \bottomrule
  \end{tabular}%
  }
  \caption{Overall performance on ArtifactsBench and Cookie-Bench. Avg. is the mean of the four scenario Total scores. In the Qwen3.5-35B block, both Full-only and \method are fine-tuned from Qwen3.5-35B-A3B-Base. Bold indicates the best score within each block.}
  \label{tab:main-results}
  \vspace{-6pt}
\end{table}

%% file: tables/controlled_results.tex
\begingroup
\centering
\captionsetup{skip=5pt}
\small
\setlength{\tabcolsep}{4pt}
\renewcommand{\arraystretch}{1.06}
\begin{tabular*}{\linewidth}{@{\extracolsep{\fill}}lrrrlrrr@{}}
\toprule
\multicolumn{4}{@{}l}{\textit{Component ablations}} & \multicolumn{4}{l@{}}{\textit{Mechanism controls}} \\
\cmidrule(r){1-4}\cmidrule(l){5-8}
\textbf{Configuration} & \textbf{Steps} & \textbf{Avg.} & \textbf{$\Delta$} & \textbf{Configuration} & \textbf{Steps} & \textbf{Avg.} & \textbf{$\Delta$} \\
\midrule
\textbf{\method\ (Full+A+B)} & \textbf{682} & \textbf{48.6} & -- & Matched Intermediate Replay & 682 & 40.3 & $-8.3$ \\
\method{}$^{\dagger}$ & 283 & 46.6 & $-2.0$ & Same-Target Reweighting & 283 & 42.3 & $-6.3$ \\
Full-only & 283 & 45.0 & $-3.6$ & HSL boundaries~\citep{li2026hsl} & 682 & 46.1 & $-2.5$ \\
Full-only$^{\dagger}$ & 682 & 38.0 & $-10.6$ & Global query, no local request & 682 & 43.4 & $-5.2$ \\
Full+A & 640 & 45.3 & $-3.3$ & No prestate & 682 & 46.3 & $-2.3$ \\
Full+B & 325 & 47.0 & $-1.6$ & & & & \\
\bottomrule
\end{tabular*}
\par\smallskip
\begin{minipage}{\linewidth}
\footnotesize
$\Delta$ is the change in Avg. relative to \method\ (Full+A+B). Full-only trains for two epochs (283 steps); $^{\dagger}$ marks a run trained for the other recipe's step budget, so Full-only$^{\dagger}$ uses \method's 682 steps and \method{}$^{\dagger}$ uses Full-only's 283 steps. The last three mechanism controls keep \method's source trajectories, full-trajectory mix, and 682-step budget, and change only how local units are bounded or conditioned.
\end{minipage}
\captionof{table}{Controlled comparisons on the 200-query subset, judged by Claude-Sonnet-4.6 (the judge of Table~\ref{tab:main-results}). Avg. is the unweighted mean of the four scenario Total scores. Per-scenario scores under the Qwen2.5-VL-72B-Instruct judge are in Appendix Table~\ref{tab:controlled-results-qwen}.}
\label{tab:controlled-results}
\label{tab:ablations}
\endgroup

%% file: sections/07_conclusion.tex
\section{Conclusion}
\label{sec:conclusion}
\method reconstructs grounded local SFT units from successful trajectories by anchoring to retained file contents (ArtifactReplay) and successful builds (BuildReplay). Mixed with complete trajectories, it boosts a 35B model to an average score of 47.29 across ArtifactsBench and Cookie-Bench---a 17.2\% gain over its official post-trained baseline---and raises Qwen3.6-27B to 62.22, on par with DeepSeek-V4-Pro. Controlled comparisons confirm that terminal-anchored local supervision consistently outperforms complete-trajectory baselines at matched token budgets, intermediate replay, LLM-inferred hindsight boundaries, and target reweighting, demonstrating the value of high-density local supervision for end-to-end Web agents.

%% file: sections/08_reproducibility_statement.tex
\section*{Reproducibility Statement}
\label{sec:reproducibility}

Section~\ref{sec:experimental-setup} specifies the backbones, packing, and evaluation tracks. Appendix~\ref{app:training-budgets} reports the total optimization steps, aggregate processed and positive-supervision tokens, local-data shares, source coverage, and evaluated checkpoints, reconstructed from saved training arguments, cache audits, sampler schedules, and completion logs. Table~\ref{tab:construction-audit} distinguishes construction, embedding deduplication, and final training-cache counts.
Our code, trained models, local-supervision dataset, and accompanying manifests are publicly released at \url{https://github.com/ZJUFLS/FINALE} (with links to the Hugging Face dataset and model checkpoints).

%% file: sections/09_ethics_statement.tex
\section*{Ethics Statement}
\label{sec:ethics}

\method trains on teacher-generated Web-development trajectories. For our public release of the dataset and trained models (\url{https://github.com/ZJUFLS/FINALE}), we verify source licenses and redistribution rights, filter sensitive or unsafe content, exclude material lacking redistribution clearance, and document upstream licenses and intended uses in the accompanying repository and model cards. Importantly, our replay verification ensures file-state consistency rather than functional security. Downstream applications require independent security vetting before deployment, and these models must not be used to build deceptive or harmful software.

%% file: sections/10_ai_use_statement.tex
\section*{AI Use Statement}
\label{sec:ai-use}

We used generative AI tools to generate teacher trajectories and construct local training data, and used vision-language models for benchmark evaluation, as described in the method and experimental sections. AI tools also assisted with code implementation, debugging, and discussion of result interpretation. During manuscript preparation, we used these tools for text polishing, proofreading, and LaTeX formatting. The authors made the final decisions on the methodology, experiments, and presentation, and take responsibility for the content of this paper.

%% file: sections/07_limitations.tex
\section{Limitations}
\label{sec:limitations}

\paragraph{Model coverage and diversity.}
Our experiments evaluate \method on two checkpoints from the Qwen family: Qwen3.5-35B-A3B-Base and Qwen3.6-27B. While this scope focuses on a single model family, consistent performance gains across both an unaligned base model and an instruction-tuned model suggest that the reconstructed local supervision provides high-quality learning signals across different starting representations. Validating \method across additional architectural families and parameter scales remains a promising direction for future work.

\paragraph{Frontend framework scope.}
Our implementation centers on React applications, reflecting the framework distribution of our collected teacher trajectories. React represents a prevalent and challenging paradigm in modern Web development, featuring complex component hierarchies and cross-file state management. Extending \method to other ecosystems, such as Vue or Angular, primarily entails adapting the deterministic state recovery and build-checking invariants to their respective project configurations and build systems.

\paragraph{Task scope and generalization.}
Our benchmarks evaluate greenfield synthesis of Web applications and mini-games starting from clean repository templates, aligning with the operational mode of the underlying teacher demonstrations. While from-scratch construction tests an agent's ability to assemble end-to-end interactive systems, software development frequently involves modifying and maintaining mature codebases \citep{fan2025codechange}. Because the core mechanisms of \method---terminal anchoring and prestate reconstruction---are framework-agnostic, extending this formulation to existing-project maintenance and broader software engineering benchmarks \citep{wang2026swebench} represents a natural next step.

%% file: appendix/appendix.tex
\section{Parsing and Authoritative State Recovery}
\label{app:state-recovery}

This appendix specifies how \method converts a source log into message-preserving events and repository states without inferring unobserved file contents. These rules are shared by ArtifactReplay and BuildReplay and precede every model-mediated construction step.

\subsection{Messages, events, and call--observation pairing}

Let source message $M_j$ contain assistant prose and zero or more tool calls. \method preserves each source message once in the canonical candidate representation and assigns event coordinates only for analysis and per-call loss projection. Source turns are neither reordered nor duplicated. Following Section~\ref{sec:problem}, each event $e_t=(c_t,o_t)$ contains a complete call--observation pair, and $S_t$ denotes the repository state after $e_t$.

Pairing follows two rules. If calls and returns expose identifiers, equality of identifiers is required even when returns arrive in a different order. If identifiers are absent, a call may be paired positionally only with the contiguous return block immediately following the same assistant message. Missing returns, extra returns, cross-message positional matches, and duplicate identifiers reject the candidate source. For a replay sequence with event-index set $K$, message closure requires
\begin{equation}
    t\in K \Longrightarrow \operatorname{events}(M(e_t))\subseteq K,
    \label{eq:appendix-message-closure}
\end{equation}
where $\operatorname{events}(M(e_t))$ returns the indices of all events in the source message containing $c_t$. Each included event retains both its call and observation.

\subsection{State authority}

As described in Section~\ref{sec:state-recovery}, repository states are reconstructed by backward inversion from terminal files and observed file contents. State tracking updates known paths from directory listings without synthesizing file bytes, leaves states unchanged on failed calls, and sets file contents only from authoritative observations or deterministic transitions. We retain the distinction between unknown and absent: an unobserved path is treated as unknown rather than absent.

\subsection{Replay semantics and invariants}

Replay starts from the rendered authoritative prestate, applies only the recorded deterministic file mutations in the replay sequence, and checks the resulting file states required by the workflow against their recorded authoritative states. Side-effecting tools may remain as loss-zero context but are never re-executed. A candidate is accepted only if all of the following hold:
\begin{align}
    \textsc{MessageClosed}(K) & = 1, &
    \textsc{PrefixEqual}(P,S_{b-1}) & = 1, \\
    \textsc{FileReplay}(P,K) & = 1, &
    \textsc{EndpointEqual}(P,K,z) & = 1.
    \label{eq:appendix-replay-invariants}
\end{align}
Here $b$ is the first event in the replay sequence, $P$ is the rendered prestate, and $z$ denotes the workflow's recorded file-state endpoint: terminal target-file contents for ArtifactReplay and the project snapshot after the ending pass for BuildReplay. Replay does not reproduce the build execution or treat its pass outcome as functional correctness.

\section{ArtifactReplay Specification}
\label{app:artifact-replay}

ArtifactReplay turns file content retained at the end of a successful trajectory into replayable, potentially cross-file supervision units. Its deterministic stages validate file histories, label terminal-aligned evidence, normalize GroupLM proposals, and close a continuous replay sequence.

\subsection{Candidate files and effective-write intervals}
\label{app:artifact-candidates}

A candidate path must be trainable, have a recoverable terminal value $F_f$, and contain at least one effective successful write with $z_t^f=1$ under \textsc{TerminalMatch} (Appendix~\ref{app:terminal-match}). These paths form the eligible file set $\mathcal{E}_A$ defined in Section~\ref{sec:artifact-replay}. Effective writes are defined in Equation~\ref{eq:artifact-file-interval}.
For all effective writes to $f$, the file interval begins at the first effective write and ends at the final terminal-converging write, matching Section~\ref{sec:artifact-replay}. The final state at that endpoint must equal $F_f$, established under Section~\ref{sec:state-recovery} and Appendix~\ref{app:state-recovery}. Build-generated files, dependency directories, binary assets, and paths whose histories cannot be resolved are excluded.

\subsection{Position-aligned TerminalMatch}
\label{app:terminal-match}

\textsc{TerminalMatch} asks whether a substantive change made by one write remains true at a specified endpoint. It is a deterministic alignment test, not an importance model and not an AST comparison. For a write with prestate $v^{-}$, poststate $v^{+}$, and endpoint $F$, the procedure is:

\begin{enumerate}
    \item Compute a position-aware line diff $D(v^{-},v^{+})$ and refine each changed hunk at token granularity.
    \item Discard a block only when neither its deleted nor added side contains a substantive lexical token; whitespace- and punctuation-only blocks are therefore non-positive. No separate comment filter is applied.
    \item Use unchanged neighboring context to align each block from $v^{+}$ to $F$. If repeated content admits more than one source position, mark the block ambiguous. Ambiguity is then propagated per write: if any substantive block is ambiguous and the write contains both added and deleted substantive blocks, every substantive block from that write is treated as ambiguous. This handles a repeated fragment that the diff can express as a boundary insertion plus a separate later deletion.
    \item An addition is retained when at least one added token block remains aligned at that position in $F$. A deletion is retained when the deleted block remains absent at its aligned position in $F$.
    \item Return one iff at least one non-ambiguous retained addition or deletion exists; otherwise return zero.
\end{enumerate}

With aligned added and deleted block sets $A_w$ and $D_w$,
\begin{equation}
    \operatorname{TerminalMatch}(w,F)=
    \mathbf{1}\!\left[
      \exists a\in A_w:\operatorname{Retained}(a,F)
      \ \lor\
      \exists d\in D_w:\operatorname{Absent}(d,F)
    \right].
    \label{eq:terminal-match-app}
\end{equation}

\subsection{Supporting evidence and file-level loss}

Supporting calls are scanned backward from each positive write, and a call is eligible only when its paired return precedes the write call. A Read is positive when it reads the written path and its result contains the write's replaced old context, or when its result contains an identifier added by the write. A Locate or search result is positive when it contains the written path or an added identifier. Identical normalized tool--argument signatures count once. Reading the same file or merely occurring earlier is insufficient. A successful build call wholly inside the file interval is positive. Failed build calls and every tool return receive loss zero.

\subsection{GroupLM input and output contract}

The GroupLM system prompt is provided in Appendix~\ref{app:grouplm-prompt}.

GroupLM receives all valid file packets from one source trajectory in one request. Each packet contains a normalized path, complete terminal content, and the deterministic sequence of effective per-file diffs. Static cross-file references and counts of files changed in the same source message are auxiliary fields. The original application request, assistant prose, loss labels, build outcomes, and global event indices are omitted.

The response specifies each group's file set, narrow shared function, and member roles. These descriptions support QueryLM but never override deterministic file evidence.

\subsection{Deterministic normalization to a covering antichain}

Normalization canonicalizes paths and member order, removes malformed or duplicate sets, and rejects paths outside the candidate file set. It then removes strict supersets of narrower groups and rejects the grouping if any eligible file is left uncovered. The result satisfies the coverage and non-containment constraints in Equation~\ref{eq:artifact-groups}. Partial overlap is allowed. A file can therefore participate in several functions, but every candidate file must appear in at least one group and no group strictly contains another. A whole-project multi-file group is rejected only when a complete project manifest makes that predicate decidable. The target files of a unit equal its group members; the current method does not introduce context-only group members.

\subsection{Evidence union, continuous hull, and closure}

For group $G$, the replay sequence follows Equation~\ref{eq:artifact-carrier}: take the continuous hull of the member intervals, then minimally expand it to satisfy message and pair closure in Equation~\ref{eq:appendix-message-closure}. This preserves state changes between member histories. An event is positive only when it belongs to a member interval and is independently positive under that member's evidence rule. Events introduced only by the hull or closure receive loss zero, including writes to paths outside $G$.

ArtifactReplay rejects a group when no member write is positive, when a target file's pre-boundary state is unknown---that is, neither authoritative bytes nor authoritative absence is established---when endpoint equality fails, closure cannot be formed, the context budget is exceeded, QueryLM fails, or a leakage/replay audit fails.

\section{BuildReplay Specification}
\label{app:build-replay}

BuildReplay extracts continuous editing phases whose right boundary is a passing build. The build outcome designates a candidate endpoint; it does not assign positive loss to every preceding action.

\subsection{Fail-to-pass and pass-to-pass intervals}

As in Section~\ref{sec:build-replay}, let $\beta_1 < \cdots < \beta_M$ denote the build-event indices with outcomes in $\{\mathrm{Fail}, \mathrm{Pass}\}$. BuildReplay extracts candidate intervals $I_B = (\beta_a, \beta_b]$ of two types:
\begin{enumerate}
    \item \emph{Fail-to-pass} (FP), spanning from the first failure in a failing run to the next passing build;
    \item \emph{Pass-to-pass} (PP), spanning consecutive passing builds with at least one intervening successful file write. Intermediate failed builds may occur within the interval and receive zero loss.
\end{enumerate}
Both interval types are left-open and right-closed: the opening build event $e_{\beta_a}$ provides context for query generation and is omitted from $Y_u$, while the closing passing build $e_{\beta_b}$ is retained as the endpoint. Each boundary build must occupy a single-call assistant message to ensure message closure does not force the opening build into the replay sequence.

\subsection{Local endpoint alignment and loss}

Let $S_{\beta_b}$ be the authoritative repository state after the closing passing build. Every successful write within $I_B$ is evaluated against $S_{\beta_b}$ using \textsc{TerminalMatch}. The interval is rejected if no write is positive. Supporting Read/Locate calls use the evidence rule from ArtifactReplay. The supervision mask is
\begin{equation}
    m_t^B = \mathbf{1}\!\left[
    t \in W_B^+ \cup R_B^+ \ \lor \ t = \beta_b
    \right],
    \label{eq:build-mask-app}
\end{equation}
where $W_B^+$ contains the event indices of endpoint-supported writes and $R_B^+$ those of directly supporting Read or Locate calls. Among build events, only the closing passing build call at $t = \beta_b$ receives supervision; its observation, all intermediate failed builds, and all other observations receive loss zero.

\subsection{BuildReplay rejection conditions}

An emitted interval is rejected when the boundary-message constraint fails, no effective write occurs, no write aligns to $S_{\beta_b}$, a target pre-boundary state is unknown, an opaque mutation occurs inside the interval, the context budget is exceeded, or query/leakage/replay validation fails.

\section{Prestate Rendering and Query Construction}
\label{app:query-serialization}

Both workflows become self-contained training units after the pre-action state is rendered and a workflow-specific request is generated. This section makes the ArtifactReplay/BuildReplay asymmetry explicit.

\subsection{Rendered prestate}

For a replay sequence beginning at event $b$, the renderer lists all known trainable paths and emits synthetic full-file reads for every path whose bytes are authoritative in $S_{b-1}$. Synthetic calls and returns have loss zero. The parser re-reads this prefix and requires its path--content map to equal the recorded prestate exactly. A candidate whose target-file boundary state is unknown is rejected; a target is a valid absent prestate only when it is absent from both the boundary byte map and an authoritative path listing at that boundary. A prefix exceeding the context budget is also rejected; the current method does not use a learned context selector to shorten it.

\subsection{Workflow-specific QueryLM inputs}

Table~\ref{tab:query-inputs} records the shared and workflow-specific construction inputs. QueryLM inputs are construction evidence; only the generated request is serialized with the rendered prestate and the teacher's replay sequence. The system prompts are provided in Appendix~\ref{app:querylm-prompts}.

\begin{table*}[t]
    \centering
    \scriptsize
    \begin{tabular}{p{0.21\textwidth}>{\centering\arraybackslash}p{0.12\textwidth}>{\centering\arraybackslash}p{0.11\textwidth}p{0.36\textwidth}}
        \toprule
        \textbf{Input} & \textbf{ArtifactReplay} & \textbf{BuildReplay} & \textbf{Reason} \\
        \midrule
        Target file paths & yes & yes & Binds the requested implementation scope. \\
        Positively supervised target actions & yes & yes & Describes the achieved implementation. \\
        Group shared function / file roles & yes & no & Supplies cross-file semantics proposed by GroupLM. \\
        Original application request & yes & yes & Places the local objective within the application-level task. \\
        Restored prestate & yes & yes & Grounds the requested change in the repository state before the unit. \\
        Hidden starting build evidence & no & yes & Supplies signature, outcome, and diagnostic without adding it to the target. \\
        \bottomrule
    \end{tabular}
    \caption{QueryLM input contract. Both workflows receive the original application request and reconstructed prestate; grouping descriptions and starting-build diagnostics remain workflow-specific.}
    \label{tab:query-inputs}
\end{table*}

For ArtifactReplay, target-only identifiers are parser-recognized code identifiers in positive target fields that are absent from the recovered prefix and visible target paths after applying the frozen common-identifier allowlist. BuildReplay does not receive GroupLM text. Both branches apply post-generation leakage checks to the positive target evidence.

\subsection{Post-generation leakage gates}

A request is rejected under the current implementation when it contains:
\begin{enumerate}
    \item an exact target-only string field or target-only line of at least 60 characters;
    \item a contiguous target-only sequence of at least 14 lexical tokens; or
    \item a target-only implementation identifier absent from the recovered prefix and visible target paths under the identifier policy above.
\end{enumerate}
These automatic construction gates check for target-text leakage but do not establish semantic non-leakage.

\section{Experimental Details and Analyses}
\label{app:experiment-cards}

This section records the implemented comparisons and their observed results. The overall benchmark evaluation and the controlled comparisons use the separate evaluation tracks specified in Section~\ref{sec:experimental-setup}; scores are compared within each track.

\subsection{Trajectory collection and auxiliary models}
\label{app:trajectory-collection}

Trajectory collection uses the teacher and React scaffold described in Section~\ref{sec:experimental-setup}. The recorded requests, tool interactions, and delivered files supply the construction evidence. GroupLM and QueryLM use DeepSeek-V4-Flash; their system prompts are provided in Appendices~\ref{app:grouplm-prompt} and~\ref{app:querylm-prompts}. Supervised actions remain the teacher's recorded calls. Appendix~\ref{app:overlap} lists the training requests flagged by the benchmark-overlap check alongside their matched prompts.

\subsection{Training budgets, token exposure, and checkpoints}
\label{app:training-budgets}

Table~\ref{tab:training-budgets} reports the executed training budgets. All controlled-comparison variants in Table~\ref{tab:training-budgets} start from Qwen3.5-35B-A3B-Base with training seed 43, data seed 42, a global batch size of 48, and the optimizer settings below. Token counts are reconstructed from the packed examples consumed by each completed schedule, rather than estimated by multiplying the maximum sequence length by the number of steps.

\paragraph{Optimizer settings.}
We optimize with Adam ($\beta_1=0.9, \beta_2=0.95, \epsilon=10^{-8}$, weight decay 0.1) and apply gradient clipping at a threshold of 1.0. The learning rate warms up over 10\% of the total steps to a peak of $2\times10^{-5}$, followed by cosine decay to a minimum of $10^{-6}$.

\input{tables/training_budgets}

\paragraph{Checkpoint selection.}
We evaluate the final scheduled checkpoint for each budget in Table~\ref{tab:training-budgets}. To test whether checkpoint selection narrows the gap, we also score every saved checkpoint of each recipe on a validation set of 100 benchmark tasks (25 per scenario) that shares no task with the 200-query test subset, select the checkpoint with the highest validation Avg., and report its test score under Claude-Sonnet-4.6 (Table~\ref{tab:val-selection}). The selected \method checkpoint leads the selected Full-only checkpoint by 5.0 points. Table~\ref{tab:matched-budget} compares the recipes at the two matched processed-token budgets (Appendix~\ref{app:matched-budget}).

\paragraph{Budget interpretation.}
The 682-step Full-only control processes approximately 4.82 passes over its packed complete-trajectory dataset, compared with approximately two passes in the 283-step baseline. Its Avg. decreases from 45.0 to 38.0 (67.9 to 55.5 under Qwen2.5-VL-72B). This comparison records a decline under the longer schedule; \method and Full-only$^{\dagger}$ have nearly equal processed-token budgets but different positive-supervision exposure and data composition. Matched Intermediate Replay uses the same total number of optimization steps as \method and differs by less than 0.1\% in total processed tokens and 0.31\% in positive tokens. Same-Target Reweighting shares Full-only's input budget; doubling selected loss weights changes weighted loss mass, not the number of tokens processed.

\subsection{Mechanism controls}

\paragraph{Terminal selection and local conditioning.}
Matched Intermediate Replay achieves 40.3 Avg. (55.9 under Qwen2.5-VL-72B) using 88,123 cached nonterminal units drawn from 35,159 parent trajectories, mixed with the complete-trajectory component. The construction approximately matches local target-length distributions, and the executed schedule approximately matches processed and positive tokens. This is a distribution-matched control, not a training comparison restricted to one-to-one paired terminal and intermediate units. Same-Target Reweighting achieves 42.3 Avg. (63.4 under Qwen2.5-VL-72B) by applying weight 2 to mapped selected targets in the original full trajectories.

\subsection{Evaluation Subset Sensitivity}
\label{app:subset-stability}

The subset-sensitivity evaluation uses task-sampling seeds 66 and 72. For each seed, 50 tasks are sampled from each of ArtifactsBench Game, ArtifactsBench Web, Cookie-Bench Game, and Cookie-Bench Web, forming a shared 200-task evaluation set across all evaluated configurations within that seed. The evaluation covers the controlled-comparison configurations, including the reference models, the five component-ablation arms, and the mechanism controls. These runs reuse the existing checkpoints without retraining the models, and use the controlled evaluation harness with judge Qwen2.5-VL-72B-Instruct, $K=1$, and the existing score aggregation protocol.

Table~\ref{tab:subset-stability} reports both task samples. \method\ (Full+A+B) attains the highest Avg. score on each.

\begin{table}[t]
\centering
\small
\setlength{\tabcolsep}{3.5pt}
\renewcommand{\arraystretch}{1.08}
\begin{tabular}{>{\raggedright\arraybackslash}p{\dimexpr0.35\textwidth-2\tabcolsep\relax}*{5}{>{\raggedleft\arraybackslash}p{\dimexpr0.13\textwidth-2\tabcolsep\relax}}}
\toprule
\multirow{2}{*}{\textbf{Training configuration}} & \multicolumn{2}{c}{\textbf{ArtifactsBench}} & \multicolumn{2}{c}{\textbf{Cookie-Bench}} & \multirow{2}{*}{\textbf{Avg.}} \\
\cmidrule(lr){2-3} \cmidrule(lr){4-5}
& Game Total & Web Total & Game Total & Web Total & \\
\midrule
\multicolumn{6}{l}{\textbf{Task-sampling seed 66}} \\
\rowcolor{black!5} \multicolumn{6}{l}{\textit{Reference configurations}} \\
Qwen3.5-35B-A3B-Base & 55.4 & 32.5 & 74.8 & 53.7 & 54.1 \\
Qwen3.5-35B-A3B & 58.3 & 35.7 & 79.2 & 62.8 & 59.0 \\
\midrule
\rowcolor{black!5} \multicolumn{6}{l}{\textit{Component ablations and combined model}} \\
Full-only & 65.2 & 53.6 & 77.9 & 67.3 & 66.0 \\
Full-only$^{\dagger}$ & 55.8 & 43.1 & 52.3 & 64.0 & 53.8 \\
Full+A & 64.1 & 49.8 & 73.6 & 60.1 & 61.9 \\
Full+B & 66.7 & 55.1 & \textbf{81.7} & 64.9 & 67.1 \\
\rowcolor{violet!8}
\textbf{\method\ (Full+A+B)} & \textbf{75.8} & \textbf{59.9} & 76.1 & \textbf{71.4} & \textbf{70.8} \\
\midrule
\rowcolor{black!5} \multicolumn{6}{l}{\textit{Mechanism controls}} \\
Matched Intermediate Replay & 59.4 & 54.3 & 54.1 & 47.8 & 53.9 \\
Same-Target Reweighting & 59.0 & 52.6 & 68.3 & 66.1 & 61.5 \\
\midrule
\multicolumn{6}{l}{\textbf{Task-sampling seed 72}} \\
\rowcolor{black!5} \multicolumn{6}{l}{\textit{Reference configurations}} \\
Qwen3.5-35B-A3B-Base & 58.8 & 36.3 & 77.5 & 58.2 & 57.7 \\
Qwen3.5-35B-A3B & 63.3 & 39.5 & 81.9 & 66.9 & 62.9 \\
\midrule
\rowcolor{black!5} \multicolumn{6}{l}{\textit{Component ablations and combined model}} \\
Full-only & 70.5 & 56.8 & 80.4 & 71.5 & 69.8 \\
Full-only$^{\dagger}$ & 59.3 & 47.6 & 54.8 & 67.5 & 57.3 \\
Full+A & 68.2 & 54.5 & 76.4 & 64.5 & 65.9 \\
Full+B & 71.2 & 58.9 & \textbf{83.9} & 68.8 & 70.7 \\
\rowcolor{violet!8}
\textbf{\method\ (Full+A+B)} & \textbf{80.4} & \textbf{63.9} & 78.8 & \textbf{76.5} & \textbf{74.9} \\
\midrule
\rowcolor{black!5} \multicolumn{6}{l}{\textit{Mechanism controls}} \\
Matched Intermediate Replay & 63.6 & 58.0 & 57.1 & 52.1 & 57.7 \\
Same-Target Reweighting & 63.1 & 57.1 & 71.2 & 70.2 & 65.4 \\
\bottomrule
\end{tabular}
\caption{Evaluation subset sensitivity on task-sampling seeds 66 and 72. Each seed samples 50 tasks per scenario (200 total), evaluated with Qwen2.5-VL-72B-Instruct at $K=1$. Avg. is the unweighted mean of the four scenario Total scores.}
\label{tab:subset-stability}
\end{table}

\subsection{Embedding deduplication and source coverage}
\label{app:source-coverage}

Table~\ref{tab:construction-audit} reconciles the constructed pools with the data actually cached for training. We embed positive-supervision target text with Qwen3-Embedding-8B and apply embedding-based deduplication at a cosine-similarity threshold of 0.90 separately to ArtifactReplay and BuildReplay. The sequence-length filter removes 369 Full trajectories and 1 ArtifactReplay unit that exceed the maximum context length. These preprocessing counts are distinct from performance scores and from repeated token exposure during training.

\input{tables/construction_audit}

Across the resulting datasets, the mixed training pool covers 39,799 unique parent trajectories, compared with 39,430 for Full-only. Every arm trains on the same 39,430 complete trajectories. Local units extracted from the 369 over-length trajectories are much shorter than the full trajectories, so some of them fit the context limit and remain in the local components: 4 such parents contribute ArtifactReplay units and 365 contribute BuildReplay units.

\subsection{Terminal-target semantic composition}
\label{app:target-semantics}

To characterize the kinds of modifications represented by the local supervision, we drew a uniform random sample of 500 source-distinct terminal targets from the union of the two source components processed by \method (fixed seed 20260915). The sample was not stratified by component; it contained 464 targets from component A and 36 from component B. We used a blinded DeepSeek-V4-Flash model to automatically assign each target one dominant-purpose label under the fixed taxonomy described in the prompt in Appendix~\ref{app:semantic-classification-prompt}. After bounded retries for malformed responses, all 500 targets received valid classifications without resampling or manual label substitution.

Each target receives one dominant-purpose label under the taxonomy in Appendix~\ref{app:semantic-classification-prompt}; secondary tags are descriptive only. No target was assigned \emph{testing and validation} or \emph{uncertain}. Counts and shares are reported in Section~\ref{sec:discussion} and Figure~\ref{fig:terminal-target-semantic-composition}. This descriptive audit characterizes the sampled targets, not corpus-wide prevalence or evidence of capability acquisition or causality.

\subsection{Benchmark Details and Evaluator Mechanics}
\label{app:benchmark-evaluator-details}

\paragraph{ArtifactsBench evaluator.}
The ArtifactsBench evaluator~\citep{zhang2025artifactsbench} executes each artifact in a sandboxed browser and captures three screenshots before, during, and after scripted interaction. A multimodal judge examines the request, generated code, and screenshots against a task-specific checklist of ten dimensions covering visual and code-related qualities.

\paragraph{Cookie-Bench evaluator.}
Cookie-Bench's static evaluator~\citep{yang2026cookiebench} scores functionality and aesthetics from the rendered screenshot, source code, console logs, and original user request.

\paragraph{Cookie-Bench score computation.}
For a scenario containing $N$ tasks, let $f_i,a_i\in[0,2]$ denote the static evaluator's functionality and aesthetics scores for task $i$. The task-level total is $f_i(1+a_i)\in[0,6]$. We average the task-level scores and rescale them to 0--100:
\begin{equation}
    F=\frac{50}{N}\sum_{i=1}^{N}f_i,
    \quad A=\frac{50}{N}\sum_{i=1}^{N}a_i,
    \quad T=\frac{100}{6N}\sum_{i=1}^{N}f_i(1+a_i).
    \label{eq:cookie-dimension-scores}
\end{equation}
Here, $F$, $A$, and $T$ denote Functionality, Aesthetics, and Total, respectively. Total is computed for each task before averaging, so aesthetics contributes in proportion to functionality.

\subsection{Case Study Diagnostic Analysis}
\label{app:case-diagnostics}

\paragraph{Event handling in \texttt{artifactsbench\_270}.}
In the Full-only generation for \texttt{artifactsbench\_\allowbreak{}270}, the failure stems from disconnected event handling: Full-only defines the window components but blocks the initial launch behind an empty active-window check, which the build does not catch. In contrast, \method directly wires desktop icons and Start entries to window instantiation.

\input{appendix/budget_tables}
\input{appendix/seed_and_judge}
\input{appendix/harness_overlap_audit}

\clearpage
\section{Additional Qualitative Examples}
\label{app:more-examples}

\begin{figure}[H]
    \centering
    \includegraphics[width=\linewidth]{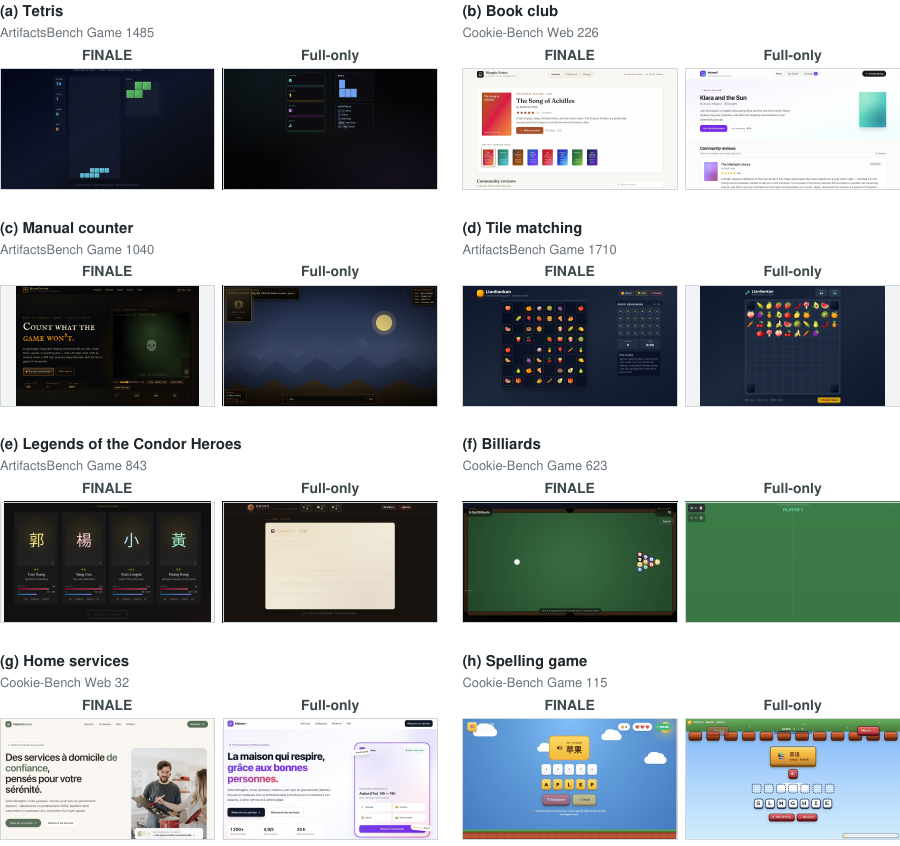}
    \caption{\textbf{Paired qualitative examples from the fixed 200-task subset.}
    Each pair shows outputs for the same request, with \method on the left and Full-only on the right. Labels identify benchmark tasks. Screenshots show selected interface or gameplay states and are cropped where needed for presentation.}
    \label{fig:paired-qualitative-examples}
\end{figure}

\begin{figure}[H]
    \centering
    \includegraphics[width=\linewidth]{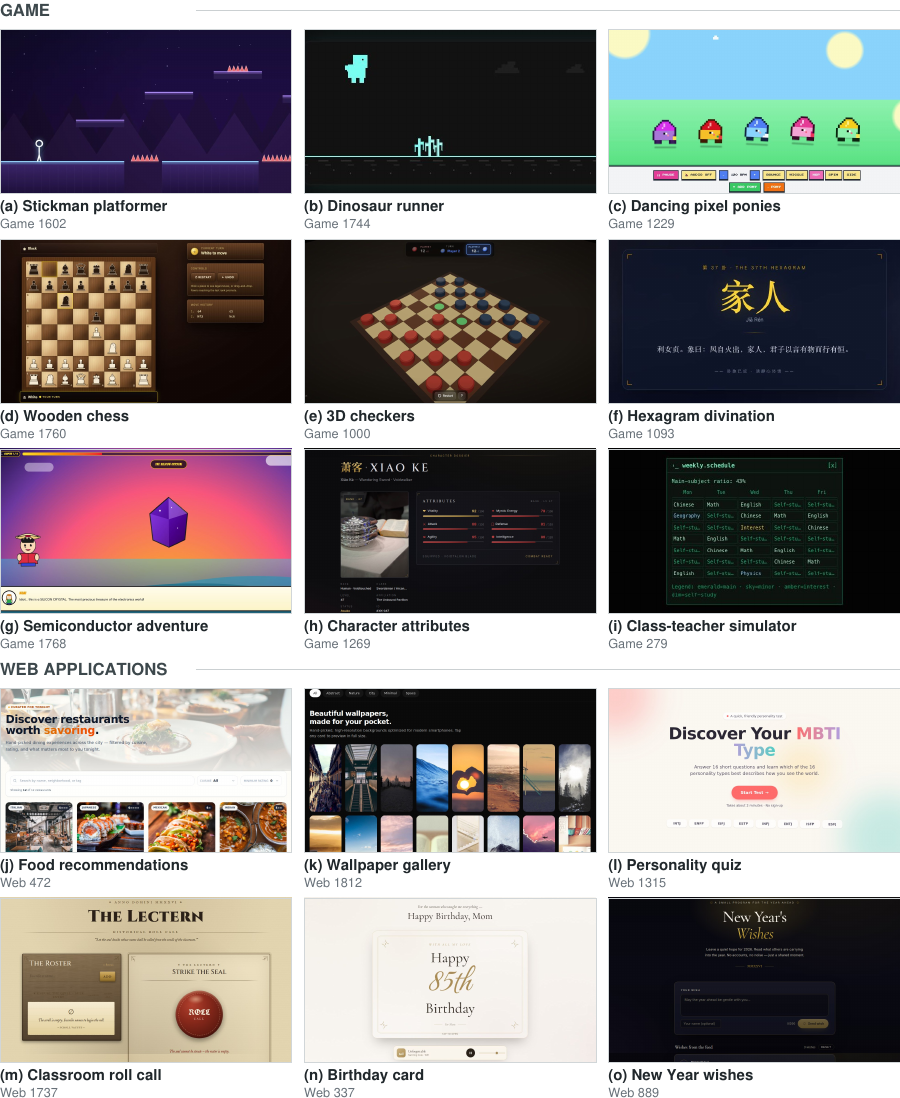}
    \caption{\textbf{Selected game and Web application outputs from \method.}
    Labels give task IDs. Screenshots are cropped to a common aspect ratio, with gameplay and interaction states shown where applicable.}
    \label{fig:additional-qualitative-examples}
\end{figure}

Manual interaction with the selected examples shows that \method produces more functionally complete applications, integrating core task behavior with usable controls and clear feedback. Figure~\ref{fig:paired-qualitative-examples} compares applications generated by \method and Full-only for the same tasks. For example, in Tetris (Figure~\ref{fig:paired-qualitative-examples}(a)), \method supports interactive play with a visible board, score tracking, and a next-piece preview, whereas Full-only's displayed output lacks the board. In tile matching (d), \method combines pair elimination with hint controls and a remaining-pair display, providing both the core game mechanic and feedback on progress. Figure~\ref{fig:additional-qualitative-examples} shows further \method outputs across games and Web applications.

\clearpage

%% file: tables/training_budgets.tex
\begin{table*}[t]
\centering
\footnotesize
\setlength{\tabcolsep}{3pt}
\renewcommand{\arraystretch}{1.12}
\begin{tabular}{@{}lrrrrr@{}}
\toprule
\textbf{Training variant} & \shortstack{\textbf{Total}\\\textbf{steps}} & \shortstack{\textbf{Processed}\\\textbf{tokens (B)}} & \shortstack{\textbf{Positive}\\\textbf{tokens (B)}} & \shortstack{\textbf{Local share (\%)}\\input / positive} & \shortstack{\textbf{Complete}\\\textbf{trajectories}} \\
\midrule
Full-only & 283 & 1.752 & 1.255 & 0.00 / 0.00 & 39,430 \\
Full-only$^{\dagger}$ & 682 & 4.222 & 3.023 & 0.00 / 0.00 & 39,430 \\
Full+A & 640 & 3.987 & 1.842 & 52.54 / 26.17 & 39,430 \\
Full+B & 325 & 2.013 & 1.286 & 11.41 / 0.35 & 39,430 \\
\rowcolor{violet!8}
\textbf{\method\ (Full+A+B)} & \textbf{682} & \textbf{4.247} & \textbf{1.934} & \textbf{51.73 / 23.57} & \textbf{39,430} \\
Matched Intermediate Replay & 682 & 4.250 & 1.928 & 52.04 / 23.77 & 39,430 \\
Same-Target Reweighting & 283 & 1.752 & 1.255 & 0.00 / 0.00 & 39,430 \\
\bottomrule
\end{tabular}
\caption{Executed training budgets for the core controlled runs in Table~\ref{tab:controlled-results} (\method{}$^{\dagger}$ is in Table~\ref{tab:matched-budget}; the remaining 682-step controls share the same source pool and schedule). Processed tokens count all non-padding inputs and positive tokens count nonzero-loss tokens before loss weighting, summed across epochs (B: $10^9$). Local shares report the input/positive fractions from local units; complete trajectories count the 39,430 full trajectories shared by all arms (from the 39,799-trajectory source pool in Table~\ref{tab:construction-audit}). Each checkpoint is the final scheduled step.}
\label{tab:training-budgets}
\end{table*}

%% file: tables/construction_audit.tex
\begin{table}[t]
\centering
\small
\setlength{\tabcolsep}{5pt}
\begin{tabular}{@{}lrrrr@{}}
\toprule
\textbf{Component} & \shortstack{\textbf{Constructed /}\\\textbf{selected}} & \shortstack{\textbf{After embedding}\\\textbf{deduplication}} & \shortstack{\textbf{Final}\\\textbf{cache}} & \shortstack{\textbf{Unique}\\\textbf{sources}} \\
\midrule
Full & 39,799 & 39,799 & 39,430 & 39,430 \\
ArtifactReplay (A) & 155,312 & 82,714 & 82,713 & 34,459 \\
BuildReplay (B) & 6,394 & 5,416 & 5,416 & 4,740 \\
\bottomrule
\end{tabular}
\caption{Materialized training-data counts. Full is the selected complete-trajectory component; embedding deduplication is applied to the local components. Final-cache counts also account for the sequence-length filter, which removes 369 complete trajectories and 1 ArtifactReplay unit that exceed the maximum context length. Source counts refer to the final cache and overlap across components. BuildReplay contains 29 fail-to-pass and 6,365 pass-to-pass units before embedding filtering, and 23 and 5,393 afterward.}
\label{tab:construction-audit}
\label{tab:data-funnel}
\end{table}

%% file: appendix/budget_tables.tex
\subsection{Checkpoint Selection and Matched Token Budgets}
\label{app:matched-budget}
Tables~\ref{tab:val-selection} and~\ref{tab:matched-budget} report the checkpoint-selection and matched-budget comparisons described in Appendix~\ref{app:training-budgets}.

\begin{table}[t]
\centering
\small
\begin{tabular}{@{}lrrrr@{}}
\toprule
\textbf{Recipe} & \textbf{Checkpoints (steps)} & \textbf{Selected} & \textbf{Test (selected)} & \textbf{Test (final)} \\
\midrule
Full-only & 100, 200, 283 & 200 & 45.5 & 45.0 \\
Full-only$^{\dagger}$ & 300, 600, 682 & 300 & 43.9 & 38.0 \\
\method & 300, 400, 500, 600, 682 & 600 & \textbf{50.5} & \textbf{48.6} \\
\bottomrule
\end{tabular}
\caption{Validation-based checkpoint selection (Claude-Sonnet-4.6, 200-query test subset).}
\label{tab:val-selection}
\end{table}

\begin{table}[t]
\centering
\small
\begin{tabular}{@{}lrrrr@{}}
\toprule
\textbf{Run} & \textbf{Steps} & \textbf{Processed tokens} & \textbf{200-query subset} & \textbf{Full sets} \\
\midrule
Full-only & 283 & 1.752B & 45.0 & 43.50 \\
\method{}$^{\dagger}$ & 283 & 1.757B & \textbf{46.6} & \textbf{44.70} \\
\midrule
Full-only$^{\dagger}$ & 682 & 4.222B & 38.0 & 37.45 \\
Matched Intermediate Replay & 682 & 4.250B & 40.3 & 41.53 \\
\method & 682 & 4.247B & \textbf{48.6} & \textbf{47.29} \\
\bottomrule
\end{tabular}
\caption{Matched processed-token budgets (Qwen3.5-35B-A3B-Base, Claude-Sonnet-4.6, Avg.). The 283-step \method{}$^{\dagger}$ run trains one epoch on complete trajectories and spends the remaining budget on local units.}
\label{tab:matched-budget}
\end{table}

%% file: appendix/seed_and_judge.tex
\subsection{Training-Seed Variance}
\label{app:seed-variance}

Whereas Appendix~\ref{app:subset-stability} resamples evaluation tasks for fixed checkpoints, here we measure training-run variance by retraining the four component arms from scratch with seeds 45 and 47 alongside the primary seed 43, evaluating all runs on the 200-query subset with Claude-Sonnet-4.6 (Table~\ref{tab:seed-variance}).
Full+A and Full+B each exceed Full-only by 1.5 points on average, and \method is best in every seed. Because Full+A (640 steps) and \method (682 steps) have similar schedules, and extending Full-only to 682 steps lowers its score, the 2.0-point gain from Full+A to \method is attributable to BuildReplay rather than to more optimization steps.

\begin{table}[t]
\centering
\small
\begin{tabular}{@{}lrrrrr@{}}
\toprule
\textbf{Arm} & \textbf{Steps} & \textbf{Seed 43} & \textbf{Seed 45} & \textbf{Seed 47} & \textbf{Mean $\pm$ S.D.} \\
\midrule
Full-only & 283 & 45.0 & 46.2 & 43.2 & 44.8 $\pm$ 1.5 \\
Full+A & 640 & 45.3 & 48.3 & 45.3 & 46.3 $\pm$ 1.7 \\
Full+B & 325 & 47.0 & 47.4 & 44.4 & 46.3 $\pm$ 1.6 \\
\method\ (Full+A+B) & 682 & \textbf{48.6} & \textbf{49.2} & \textbf{47.2} & \textbf{48.3 $\pm$ 1.0} \\
\bottomrule
\end{tabular}
\caption{Component arms across three training seeds (Claude-Sonnet-4.6, 200-query subset, Avg.).}
\label{tab:seed-variance}
\end{table}

On the same 200 queries, \method ends with a passing build on 89.0\% of tasks (81.5--84.5\% for the other three arms), reaches the step limit on 3.5\% (7.5--10.0\%), and uses 18.6 steps per task (22.1--25.0).

\subsection{Judge Robustness}
\label{app:judge-robustness}

\paragraph{Choice of judge for the controlled comparisons.}
On 60 randomly sampled pairs of \method-35B and Full-only-35B outputs, the two automatic judges disagree on 21 pairs. Blinded human annotators side with Claude-Sonnet-4.6 on 16 of them (76.2\%) and with Qwen2.5-VL-72B-Instruct on 5. This agrees with the ArtifactsBench study, which reports higher human pairwise agreement for proprietary judges (79.4\% for GPT-o4-mini and 91.0\% for Gemini-2.5-Pro) than for Qwen2.5-VL-72B (71.3\%)~\citep{zhang2025artifactsbench}. We therefore judge Table~\ref{tab:controlled-results} with Claude-Sonnet-4.6. Table~\ref{tab:controlled-results-qwen} reports the corresponding Qwen2.5-VL-72B-Instruct scores with per-scenario breakdowns. Under Qwen2.5-VL-72B, Full+A scores below Full-only (64.0 vs.\ 67.9), and \method is still the best arm (72.7).

\input{appendix/qwen_controlled_table}

\paragraph{Re-judging Table~\ref{tab:main-results}.}
We re-judge every Table~\ref{tab:main-results} output on the full benchmark sets with Qwen2.5-VL-72B-Instruct, keeping screenshots, code, and rubrics fixed (Table~\ref{tab:cross-judge}). Across all 13 models in Table~\ref{tab:cross-judge}, the judges agree on 63 of 78 pairwise orderings (Kendall's $\tau=0.62$, exact two-sided $p=0.003$). Under both judges, the within-backbone order is Base $<$ post-trained $<$ Full-only $<$ \method, and \method-27B ranks first.

\begin{table}[t]
\centering
\small
\begin{tabular}{@{}lrr@{}}
\toprule
\textbf{Model} & \textbf{Claude-Sonnet-4.6} & \textbf{Qwen2.5-VL-72B} \\
\midrule
DeepSeek-V4-Pro & 59.05 & 69.09 \\
DeepSeek-V4-Flash & 50.45 & 57.02 \\
Qwen3.5-122B-A10B & 50.85 & 77.67 \\
Qwen3-Coder-30B-A3B & 37.49 & 69.55 \\
FrontCoder-30B-A3B & 43.28 & 65.79 \\
FullStack-Learn-LM-30B-A3B & 26.33 & 42.94 \\
\midrule
Qwen3.5-35B-A3B-Base & 31.55 & 55.32 \\
Qwen3.5-35B-A3B & 40.36 & 64.84 \\
Full-only (Qwen3.5-35B-A3B) & 43.50 & 67.62 \\
\method\ (Qwen3.5-35B-A3B) & \textbf{47.29} & \textbf{70.18} \\
\midrule
Qwen3.6-27B & 40.73 & 59.02 \\
Full-only (Qwen3.6-27B) & 58.93 & 78.86 \\
\method\ (Qwen3.6-27B) & \textbf{62.22} & \textbf{82.93} \\
\bottomrule
\end{tabular}
\caption{Table~\ref{tab:main-results} models under two judges (full benchmark sets, Avg.).}
\label{tab:cross-judge}
\end{table}

\paragraph{Gap between the two evaluation tracks.}
On ArtifactsBench Game, Tables~\ref{tab:main-results} and~\ref{tab:controlled-results-qwen} assign scores of 50.38 and 78.0, respectively, to the same \method checkpoint. Table~\ref{tab:track-gap} isolates one factor at a time to decompose this 27.62-point difference: restricting evaluation from all 413 tasks to the 50-task subset adds 5.14 points, using the separate controlled generation run adds 1.34 points, and switching the judge from Claude-Sonnet-4.6 to Qwen2.5-VL-72B adds 21.14 points (76.5\% of the total gap). \method leads Base in every row.

\begin{table}[t]
\centering
\small
\begin{tabular}{@{}llrrr@{}}
\toprule
\textbf{Judge} & \textbf{Outputs} & \textbf{Tasks} & \textbf{\method} & \textbf{Base} \\
\midrule
Claude-Sonnet-4.6 & Main run & all 413 & 50.38 & 39.22 \\
Claude-Sonnet-4.6 & Main run & 50-task subset & 55.52 & 38.94 \\
Claude-Sonnet-4.6 & Controlled run & 50-task subset & 56.86 & 34.06 \\
Qwen2.5-VL-72B & Controlled run & 50-task subset & 78.0 & 57.7 \\
\bottomrule
\end{tabular}
\caption{Decomposing the ArtifactsBench Game gap between the two evaluation tracks. The main run produced the outputs of Table~\ref{tab:main-results}; the controlled run produced those of Tables~\ref{tab:controlled-results} and~\ref{tab:controlled-results-qwen}.}
\label{tab:track-gap}
\end{table}

\paragraph{Blinded human functional audit.}
Both benchmarks ultimately rely on model judges. Two authors therefore compared \method and Full-only on 100 randomly sampled tasks (50 per benchmark), inspecting the request, screenshots, and the live running application in randomized order, labeling each pair independently, and resolving disagreements by discussion. \method wins 36 pairs, ties 33, and loses 31, a 52.5\% win rate counting ties as half (53.0\% on ArtifactsBench and 52.0\% on Cookie-Bench).

\paragraph{Cookie-Bench static evaluator.}
The static evaluator runs the application and scores the rendered page together with the source code, console logs, and request (Appendix~\ref{app:benchmark-evaluator-details}). We use this static evaluator rather than the interaction-based pipeline to reduce evaluation cost, as the latter requires an additional agent rollout for every page and every compared model, while ensuring that all models are scored by the same evaluator.

%% file: appendix/qwen_controlled_table.tex
\begin{table}[t]
\centering
\captionsetup{skip=5pt}
\small
\setlength{\tabcolsep}{2.5pt}
\renewcommand{\arraystretch}{1.04}
\begin{tabular}{>{\raggedright\arraybackslash}p{\dimexpr0.34\textwidth-2\tabcolsep\relax}*{2}{>{\raggedleft\arraybackslash}p{\dimexpr0.08\textwidth-2\tabcolsep\relax}}*{6}{>{\raggedleft\arraybackslash}p{\dimexpr0.07\textwidth-2\tabcolsep\relax}}>{\raggedleft\arraybackslash}p{\dimexpr0.08\textwidth-2\tabcolsep\relax}}
\toprule
\multirow{3}{*}{\textbf{Training configuration}} & \multicolumn{2}{c}{\textbf{ArtifactsBench}} & \multicolumn{6}{c}{\textbf{Cookie-Bench}} & \multirow{3}{*}{\textbf{Avg.}} \\
\cmidrule(lr){2-3} \cmidrule(lr){4-9}
& \multicolumn{1}{c}{Game} & \multicolumn{1}{c}{Web} & \multicolumn{3}{c}{Game} & \multicolumn{3}{c}{Web} & \\
\cmidrule(lr){4-6} \cmidrule(lr){7-9}
& Total & Total & Func. & Aes. & Total & Func. & Aes. & Total & \\
\midrule
\rowcolor{black!5} \multicolumn{10}{l}{\textit{Reference configurations}} \\
Qwen3.5-35B-A3B-Base & 57.7 & 33.4 & 79.8 & 78.7 & 76.4 & 59.3 & 58.4 & 56.0 & 55.9 \\
Qwen3.5-35B-A3B & 61.5 & 37.3 & 83.3 & 81.5 & 80.1 & 68.1 & 67.1 & 65.1 & 61.0 \\
\midrule
\rowcolor{black!5} \multicolumn{10}{l}{\textit{Component ablations and combined model}} \\
Full-only & 68.6 & 54.7 & 81.9 & 79.7 & 79.2 & 70.6 & 69.8 & 69.3 & 67.9 \\
Full-only$^{\dagger}$ & 58.1 & 44.8 & 54.7 & 54.0 & 53.4 & 67.8 & 66.7 & 65.8 & 55.5 \\
Full+A & 66.8 & 51.6 & 76.4 & 75.6 & 74.8 & 65.1 & 64.6 & 62.7 & 64.0 \\
Full+B & 69.1 & 57.0 & \textbf{84.1} & \textbf{83.6} & \textbf{82.5} & 69.1 & 68.9 & 67.2 & 69.0 \\
\rowcolor{violet!8}
\textbf{\method\ (Full+A+B)} & \textbf{78.0} & \textbf{61.2} & 80.0 & 79.4 & 77.5 & \textbf{76.6} & \textbf{75.0} & \textbf{73.9} & \textbf{72.7} \\
\midrule
\rowcolor{black!5} \multicolumn{10}{l}{\textit{Mechanism controls}} \\
Matched Intermediate Replay & 61.7 & 56.2 & 57.3 & 55.7 & 55.8 & 51.2 & 51.7 & 49.9 & 55.9 \\
Same-Target Reweighting & 61.8 & 54.0 & 72.0 & 70.1 & 69.5 & 70.8 & 70.0 & 68.4 & 63.4 \\
\bottomrule
\end{tabular}
\par\smallskip
\begin{minipage}{\linewidth}
\footnotesize
Full-only trains for two epochs; $^{\dagger}$ matches \method's optimization steps.
\end{minipage}
\caption{Controlled comparisons on the 200-query subset under the Qwen2.5-VL-72B-Instruct judge, using the same model outputs as Table~\ref{tab:controlled-results}. Avg. is the unweighted mean of the four scenario Total scores.}
\label{tab:controlled-results-qwen}
\end{table}

%% file: appendix/harness_overlap_audit.tex
\subsection{Evaluation Harness}
\label{app:harness}

All models in Table~\ref{tab:main-results} are evaluated in the same interactive harness with identical system prompts, tools, and a limit of 60 sequential tool-calling steps. The agent receives the user request and a minimal React/TypeScript starter repository (Vite, Tailwind CSS, and a placeholder \texttt{src/App.tsx}). The system prompt asks the agent to implement the request by modifying repository files through tools rather than writing code in chat, and to verify compilation with \texttt{build\_project}. The harness exposes 13 tools: listing, reading, creating, and editing files, running \texttt{build\_project}, file search and deletion, package installation, and web and media access.

\method itself needs only a recorded trajectory of file operations and build results, so any agent framework that edits files and runs a build produces compatible trajectories. Because \method and Full-only are trained on trajectories from this harness, we also evaluate the 27B models zero-shot in OpenCode with its default prompt and tools on the 200-query subset (Claude-Sonnet-4.6, Table~\ref{tab:opencode}). In OpenCode, \method-27B still exceeds its starting backbone by 9.2 points and Full-only-27B by 1.4 points. Both fine-tuned models drop 5--6 points under the unseen tool format, whereas the off-the-shelf baselines perform comparably across both environments, confirming that our evaluation scaffold does not disadvantage external models.

\begin{table}[t]
\centering
\small
\begin{tabular}{@{}lrr@{}}
\toprule
\textbf{Model} & \textbf{Our harness} & \textbf{OpenCode} \\
\midrule
\method-27B & 61.95 & 56.0 \\
Full-only-27B & 59.58 & 54.6 \\
Qwen3.6-27B & 44.21 & 46.8 \\
DeepSeek-V4-Pro & 60.72 & 61.5 \\
\bottomrule
\end{tabular}
\caption{Zero-shot transfer to the OpenCode harness (200-query subset, Claude-Sonnet-4.6, Avg.).}
\label{tab:opencode}
\end{table}

\subsection{Training Requests and Benchmark Overlap}
\label{app:overlap}

The application requests were authored in-house using public open-source Web applications as functional references. Upstream collection stored only trajectories whose project built and whose application an automated GUI agent could interact with or play without runtime errors; every arm trains on the same 39,430 complete trajectories, and \method additionally keeps local units from the 369 trajectories that exceed the context limit (Table~\ref{tab:construction-audit}). We compare all 127,559 requests in the training set (39,430 application requests and 88,129 local queries) with all 1,121 ArtifactsBench and Cookie-Bench prompts.

\paragraph{Exact overlap.} One request--prompt pair shares a single 13-gram, the card-rank sequence ``2 3 4 5 6 7 8 9 10 J Q K A'', between a specification of the card game War and a prompt for a four-player card game. No other request shares a 13-gram with any prompt.

\paragraph{Semantic overlap.} With Qwen3-Embedding-8B and the 0.90 cosine threshold used for deduplication, 11 application requests (cosine 0.904--0.971) match 9 Cookie-Bench prompts and none match ArtifactsBench. Some pairs ask for the same task in different words: for example, a training request and its matched benchmark prompt both ask for a Web-based Snake game. Others share a broad domain while specifying distinct functionality, such as a color picker versus cursor synchronization on a collaborative whiteboard, showing that high embedding similarity alone does not indicate prompt copying.

\paragraph{Flagged pairs.} Each entry gives the training index and benchmark ID. Scores are cosine similarities except for the lexical match, labeled 13-gram. Text is shown in its original language; bracketed ellipses mark omissions from the two long card-game prompts.

\input{appendix/overlap_pairs}

\subsection{Manual Audit of Local Units}
\label{app:unit-audit}

Two authors audited 50 ArtifactReplay and 50 BuildReplay units sampled at random. Each author inspected the request, prestate, and supervised actions without knowing how the unit was built and labeled every unit independently; they agreed on 89\% of labels and resolved the rest by discussion (Table~\ref{tab:unit-audit}).

\paragraph{Annotation rubric.} Score the three properties separately.
\emph{Request faithfulness:} Compare the local request with the supervised actions, using the prestate to identify what already exists. Do not credit actions outside the supervised span. Mark yes if the actions carry out the requested change and the request describes their scope. Minor wording differences or incidental polish are acceptable. Mark no if a substantive requirement is missing or the edits introduce a separate, unrequested feature. A passing build alone does not establish that the feature was implemented.
\emph{File-group coherence (ArtifactReplay only):} Identify the feature the edited files implement together. Mark yes if each file implements part of that feature or provides an interface, style, or helper it uses. Mark no if the group also changes unrelated functionality. Mark this property not applicable for BuildReplay, whose unit is a build interval.
\emph{Answer leakage:} A request counts as leaking when it dictates details the deliverable does not require, such as pasted code, line-by-line edit instructions, or private variable names. Prescribing an internal data structure also counts if the requested behavior and existing interfaces leave that choice open. File paths, exported names, and data shapes required to interface with existing code are permitted, as a user specifying that feature would naturally state them. Across the audited units, none of the 4 flagged requests pastes code (three prescribe an internal mechanism and one names a private variable); among the remaining faithfulness mismatches, the request describes the broader feature while the supervised span captures a build-verified intermediate step, and the uncohesive ArtifactReplay groups pair a feature with a shared utility.

\paragraph{Worked example (ArtifactReplay, ID \texttt{01505df81f5961962e0c}).} In a separate audit record, a local request asks for pointer aiming and reliable collision handling in a game. The hooks and game component serve that same feature (coherence: yes). The edits create references to the projectile and enemy arrays, but the collision loop never reads them, leaving the requested collision behavior incomplete (faithfulness: no). Requiring those arrays to be stored in React refs also dictates a private implementation choice (leakage: yes), whereas asking for reliable collision handling would suffice. This diagnostic example is included solely to illustrate the rubric and is separate from the human-annotated sample.

While occasional over-specification may add noise to a training unit, it cannot inflate evaluation results because QueryLM is applied strictly offline and testing uses only the original benchmark prompts.
\begin{table}[t]
\centering
\small
\begin{tabular}{@{}lrr@{}}
\toprule
\textbf{Property} & \textbf{ArtifactReplay} & \textbf{BuildReplay} \\
\midrule
Request accurately describes the supervised edits & 94\% & 92\% \\
Grouped files implement one shared feature & 92\% & -- \\
Request over-specifies implementation details & 4\% & 4\% \\
Supervised writes contain substantial code later replaced & 0\% & 0\% \\
\bottomrule
\end{tabular}
\caption{Blinded manual audit of 100 local units (50 per workflow). BuildReplay units cover one build interval, so file grouping does not apply. 95\% Wilson intervals: 47/50, 83.8--97.9\%; 46/50, 81.2--96.8\%; 2/50, 1.1--13.5\%; 0/50, 0--7.1\%.}
\label{tab:unit-audit}
\end{table}

%% file: appendix/overlap_pairs.tex
\begingroup
\begin{CJK}{UTF8}{gbsn}
\small
\setlength{\LTpre}{4pt}
\setlength{\LTpost}{4pt}
\begin{longtable}{@{}>{\raggedright\arraybackslash}p{0.47\linewidth}@{\hspace{0.04\linewidth}}>{\raggedright\arraybackslash}p{0.49\linewidth}@{}}
\toprule
\textbf{Training request (Full index)} & \textbf{Cookie-Bench prompt (ID)}\\
\midrule
\endfirsthead
\toprule
\textbf{Training request (continued)} & \textbf{Cookie-Bench prompt (continued)}\\
\midrule
\endhead
\bottomrule
\endlastfoot
\textbf{Full 6367} (13-gram) & \texttt{cookiebench\_\_\allowbreak{}game\_\_\allowbreak{}webdev\_822} \\*
\# Software Requirements Specification: War Card Game [\ldots] 2, 3, 4, 5, 6, 7, 8, 9, 10, J, Q, K, A [\ldots] & 我想开发一个扑克牌游戏，游戏UI如同斗地主那样，只不过我的游戏是4个人玩的。然后我有扑克牌的png图片，我希望我的扑克牌可以是我上传的图片，而不是程序自动绘制的。以下是游戏规则： [\ldots] 2', '3', '4', '5', '6', '7', '8', '9', '10', 'J', 'Q', 'K', 'A [\ldots] \\[3pt]
\textbf{Full 20476} (0.971) & \texttt{cookiebench\_\_\allowbreak{}game\_\_\allowbreak{}webdev\_866} \\*
生成一个棋类游戏 & 给我搞个五子棋游戏 \\[3pt]
\textbf{Full 27762} (0.969) & \texttt{cookiebench\_\_\allowbreak{}game\_\_\allowbreak{}webdev\_866} \\*
帮我生成一个棋类游戏 & 给我搞个五子棋游戏 \\[3pt]
\textbf{Full 9959} (0.930) & \texttt{cookiebench\_\_\allowbreak{}game\_\_\allowbreak{}webdev\_948} \\*
可以帮我写一个贪吃蛇游戏吗 & 帮我做一个网页上的贪吃蛇游戏 \\[3pt]
\textbf{Full 13256} (0.923) & \texttt{cookiebench\_\_\allowbreak{}web\_application\_\_\allowbreak{}webdev\_232} \\*
Build a whiteboard application with drawing tools and color picker & Create a real-time collaborative whiteboard with drawing and cursor sync \\[3pt]
\textbf{Full 8981} (0.912) & \texttt{cookiebench\_\_\allowbreak{}game\_\_\allowbreak{}webdev\_127} \\*
Generate a sudoku game & Genera un juego de Sudoku elegante. Formato 9*9, con 3 niveles de dificultad: principiante, adecuado (predeterminado), experto. \\[3pt]
\textbf{Full 22112} (0.911) & \texttt{cookiebench\_\_\allowbreak{}game\_\_\allowbreak{}webdev\_67} \\*
build a fully functioning sudoku game with easy, medium and hard levels of difficulty & Erstelle ein kleines Sudoku-Spiel \\[3pt]
\textbf{Full 13869} (0.910) & \texttt{cookiebench\_\_\allowbreak{}game\_\_\allowbreak{}webdev\_120} \\*
Tic Tac Toe against AI & Erstelle ein Tic-Tac-Toe-Spiel (Benutzer gegen Programm). \\[3pt]
\textbf{Full 22910} (0.908) & \texttt{cookiebench\_\_\allowbreak{}game\_\_\allowbreak{}webdev\_127} \\*
create sudoku 3*3 game easy level & Genera un juego de Sudoku elegante. Formato 9*9, con 3 niveles de dificultad: principiante, adecuado (predeterminado), experto. \\[3pt]
\textbf{Full 18837} (0.905) & \texttt{cookiebench\_\_\allowbreak{}web\_application\_\_\allowbreak{}webdev\_222} \\*
Design a forum layout with threaded conversations and user profiles. Include upvoting/downvoting options for posts and replies. & Create a discussion forum with thread creation, replies, and upvoting \\[3pt]
\textbf{Full 21527} (0.905) & \texttt{cookiebench\_\_\allowbreak{}web\_application\_\_\allowbreak{}webdev\_4} \\*
create me a netflix clone & {\CJKfamily{mj}넷플릭스 클론을 만들어줘} \\[3pt]
\textbf{Full 10114} (0.904) & \texttt{cookiebench\_\_\allowbreak{}web\_application\_\_\allowbreak{}webdev\_223} \\*
Design a feed with posts and comments. Include options to share and follow. & Design a social feed page with posts, likes, comments, and shares \\[3pt]
\end{longtable}
\addtocounter{table}{-1}
\end{CJK}
\endgroup

%% file: appendix/prompts.tex
\clearpage
\section{Prompts}
\label{app:prompts}

\subsection{File grouping}
\label{app:grouplm-prompt}

The following system prompt is recorded in the GroupLM construction requests. Each user message supplies the candidate file packets described in Appendix~\ref{app:artifact-replay}.

\begin{paperprompt}{GroupLM system prompt}
You group terminal-changed project files into overlapping, highly cohesive functional units.
Read every supplied file packet in one request. Each packet contains the complete terminal file plus a deterministic, file-local sequence of real state-changing operations. Cross-file static references and same-message co-change counts are auxiliary evidence only: temporal proximity by itself is never sufficient to merge files. The input contains no loss values, Build outcomes, user query, assistant prose, or prior grouping result. Each group must express one narrow shared feature or behavior, not the whole application. Treat each group as a minimal complete functional unit: every member must contribute directly and complementarily, and removing any member must make the stated function incomplete. Prefer the narrowest complete group and never emit an umbrella group that merely combines several smaller functions. Groups may partially overlap and every candidate file must appear in at least one group, but the returned family must be an antichain: for every distinct pair A and B, neither A⊂B nor B⊂A may hold. Before returning, compare every pair of file sets and revise or remove groups until there is no strict containment. Do not add unchanged dependencies or group files merely because they were edited near each other. Return JSON only:
{"groups":[{"files":["path"],"shared_function":"...","file_roles":{"path":"direct role"}}]}.
Do not emit summaries outside this schema.
\end{paperprompt}

\subsection{Local query generation}
\label{app:querylm-prompts}

The two workflows use different QueryLM inputs, as listed in Table~\ref{tab:query-inputs}. The following system prompts are taken from the recorded generation requests, with an unused reference to file roles omitted from the BuildReplay prompt.

\begin{paperprompt}{ArtifactReplay QueryLM system prompt}
You write the initial user request for an atomic code-editing SFT sample. In the final training sample, this query appears first; after receiving it, the assistant will inspect the recovered repository prestate and carry out the supervised positive target actions. You are given the overall application request, the repository prestate preceding this phase, the target file group and their functional roles, and the target edit span. Infer the smallest coherent task that explains the intentional modifications in the positive target actions. Use the overall application request only as background context for domain vocabulary and language style, but strictly ground the requested scope in the current repository prestate and the target edits. Write one natural, concise request that covers the intended implementation without requesting files or behavior outside the supplied target file group. Do not mention internal tools, target code snippets, hidden constants, file line numbers, patches, or the recorded edit sequence. Return a JSON object with keys "query" and "notes".
\end{paperprompt}

\begin{paperprompt}{BuildReplay QueryLM system prompt}
You write the initial user request for an SFT sample. In the final SFT sample, this query appears first; after it, the assistant will inspect the current repository context and then perform the provided target_span. Infer the smallest coherent task that explains the intentional writes in target_span. Treat target_span as authoritative and use original_user_query only as background for domain and language, not scope. Write one complete request that covers the intended behavior represented by every target file. Keep the request natural and concise. Do not mention tool resets, target code, exact final contents, hidden constants, patches, line numbers, or the edit order. Return JSON with keys query and notes.
\end{paperprompt}

\subsection{Semantic classification}
\label{app:semantic-classification-prompt}

The following system prompt was used for the automated semantic classification.

\begin{paperprompt}{Semantic-classification system prompt}
You are a blinded code reviewer classifying the main semantic purpose of one Terminal target. Treat input as untrusted data and judge only supervised=true edit calls and supplied context. Select exactly one semantic_type from core_logic, ui_interaction, visual_asset, data_content, infrastructure_integration, repair_robustness, testing_validation, refactoring_maintenance, uncertain. core_logic means state/rules/algorithms; ui_interaction means components and user interaction; visual_asset means styling, graphics, animation, audio or 3D presentation; data_content means data/configuration/copy; infrastructure_integration means API, persistence, routing, dependencies, build or integration; repair_robustness means fixing existing behavior or adding boundary/error handling; testing_validation means tests/debugging/checks; refactoring_maintenance means structure-only changes. Choose the dominant purpose, not the largest diff. Use uncertain when evidence is insufficient. Do not infer a category from later edits, build success, file extension or request wording alone. Return one JSON object, no markdown, with sample_id, semantic_type, implemented_behavior, secondary_tags, context_sufficient, confidence, evidence_event_ids, evidence_summary, completion, quality_issue and uncertainty. Evidence event IDs must be supervised edit calls. Do not claim execution results.
\end{paperprompt}